\documentclass[11pt,a4paper]{article}

\usepackage[utf8]{inputenc}
\usepackage[T1]{fontenc}
\usepackage{amsmath,amssymb}
\usepackage{graphicx}
\usepackage{float}
\usepackage{booktabs}
\usepackage{geometry}
\usepackage{microtype}
\usepackage{natbib}
\usepackage{xurl}
\usepackage{hyperref}
\usepackage{xcolor}

\hypersetup{
  colorlinks=true,
  linkcolor=black,
  citecolor=black,
  urlcolor=blue,
  pdftitle={Climate-driven agent-based scenario modeling of Puccinia menthae epidemics in oregano-growing areas of northern Chile},
  pdfauthor={Nicolas Saez},
  pdfsubject={Plant disease epidemiology; climate-driven stochastic agent-based model}
}

\title{\textbf{Climate-driven agent-based scenario modeling of
\textit{Puccinia menthae} epidemics in oregano-growing areas of northern Chile}}

\author{Nicol\'as S\'aez\\[0.3em]
\small Department of Physics, University of Tarapac\'a, Arica, Chile
}

\date{}

\begin{document}
\maketitle

\begin{abstract}
Rust fungi may affect oregano (Origanum vulgare) production in northern Chile, but climatic influences on local epidemic spread remain uncertain. We present a spatial stochastic susceptible-exposed-infectious agent-based model for exploratory Puccinia menthae scenarios in Socoroma, Ticnamar, and Chapiqui\~na. Daily observations from the Chilean Meteorological Directorate (2020-2024) yielded 1,672 days with simultaneous quality-controlled temperature and relative-humidity records at all three stations (91.5\% coverage). The model represents plants on a $50\times50$ lattice and combines temperature suitability, meteorological moisture proxies, distance-weighted infectious exposure, and temperature-dependent latency. In a 100-day 2021 benchmark (100 Monte Carlo replicates per locality), mean infectious plants on day 100 were 74.8 in Chapiqui\~na, 71.4 in Socoroma, and 66.4 in Ticnamar, with overlapping simulation intervals. A 36-setting sensitivity sweep (2,160 simulations) identified transmission intensity and dispersal scale as major drivers of cumulative incidence. Chapiqui\~na had the highest mean cumulative incidence in 30 of 36 settings, but paired bootstrap supported its lead at the 95\% level in only 18 settings (7 under independent resampling). A separate Monte Carlo convergence study comprised 10,500 simulations across seven representative settings and indicated that 20 replicates may be insufficient for stable locality rankings. These outputs are scenario comparisons, not calibrated disease forecasts or evidence of confirmed P. menthae occurrence in Chile. Field confirmation of pathogen identity and measurements of leaf wetness, transmission, and dispersal are needed for validation.
\end{abstract}

\textit{Puccinia menthae}; \textit{Origanum vulgare}; spatial epidemiology;
climate-driven modeling; Andean agriculture.

\section{Introduction}

Oregano (\textit{Origanum vulgare}) is an established crop in the high-altitude
agricultural communities of the Putre precordillera in the Arica and Parinacota
Region of northern Chile. The ``Or\'egano de la Precordillera de Putre'' is a
registered Chilean geographical indication and is produced at approximately
3,000--3,500 m above sea level \citep{inapi_oregano,goykovic1995,indap2022}. Understanding potential
biological constraints on this crop is therefore relevant to both agricultural
production and the conservation of a locally differentiated product.

\textit{Puccinia menthae} is a rust fungus associated with hosts in the Lamiaceae.
Controlled experiments on peppermint showed a strong environmental dependence of
the uredinial cycle: urediniospore germination required at least approximately six
hours of leaf wetness, infection was favored over a broad temperature interval with
an optimum near $20^\circ$C, and the latent period decreased strongly as temperature
increased \citep{edwards1998,magarey2005,huber1992}. More recently, \textit{P. menthae} was confirmed as
the causal agent of leaf rust on \textit{O. vulgare} in commercial oregano fields
in Mexico using morphological, molecular, phylogenetic, and pathogenicity evidence
\citep{solanobaez2026}. Isolate- and host-dependent thermal differences
documented in mint provide an additional reason not to transfer
peppermint parameters unchanged to oregano
\citep{beresford1982,johnson2013menthae}.

The present study does not constitute a first report of \textit{P. menthae} in
Chile. No taxonomic or molecular identification of the pathogen was performed in
the three Chilean localities considered here. Instead, \textit{P. menthae} is used
as the target pathosystem for an exploratory climate-driven scenario analysis.
The pathogen-specific biological starting point is documented in
\citet{edwards1998}, while the oregano host association was established for
Mexico by \citet{solanobaez2026}; neither source demonstrates pathogen
presence in the Chilean study locations.

Plant disease epidemics develop through interacting temporal and spatial processes.
Host arrangement, inoculum pressure, dispersal distance, and environmental
heterogeneity can generate spatial patterns that are not captured by perfectly mixed
models \citep{madden2007epidemics,turechek2013scale,vanderplank1963,vandenbosch1999}. Agent-based models are useful
for representing individual plants, explicit locations, and interactions with a
time-varying environment \citep{zhang2020abm,grimm2006}. Spatially explicit stochastic models
can also be used to identify epidemiological parameters that most strongly determine
disease spread even when biological knowledge remains incomplete
\citep{cunniffe2014control,cunniffe2015,parnell2017}.

Here we develop a stochastic spatial model to examine how daily meteorological
variation may interact with short-range dispersal in oregano-growing localities of
northern Chile. The objectives were to: (i) construct a quality-controlled daily
meteorological dataset for Socoroma, Ticnamar, and Chapiqui\~na; (ii) formulate a
biologically constrained susceptible--exposed--infectious model; (iii) compare
short-term epidemic scenarios under the meteorological conditions of the three
localities; and (iv) evaluate the robustness of site comparisons to uncertainty in
transmission intensity, moisture response, and spatial dispersal. Because several
parameters lack local field estimates, the model is explicitly treated as a
scenario-analysis framework rather than a calibrated forecasting system. This
boundary between model-based exploration and validation against empirical data
is important in the model-evaluation literature
\citep{oreskes1994,augusiak2014,grimm2014trace}.

\section{Scientific background and related work}
\label{sec:related}

\subsection{From plant disease progress curves to spatial epidemics}

The quantitative study of disease progress was shaped by the distinction
between infection, symptom expression, and the production of secondary
inoculum. Van der Plank's framework and the modern treatment of plant
pathogen epidemics formalized the effects of apparent infection rates,
susceptible host depletion, latent periods, and infectious periods on
observed epidemic trajectories \citep{vanderplank1963,vanderplank1965,madden2007epidemics}.

A compartmental epidemic curve summarizes changes in aggregate disease burden,
but spatial interactions can alter epidemic fronts and local incidence even
when mean climatic conditions are similar. Models of focal epidemic spread
and multiscale spatial analysis have demonstrated why host arrangement,
local connectivity, and the scale of observation must be represented
explicitly when assessing spatial propagation \citep{vandenbosch1999,turechek2013scale,shaw2014}.

The spatial organization of agricultural fields also links plant pathology
to landscape-level surveillance and decision-making. Research on disease
management under incomplete knowledge and targeted surveillance has
shown the value of stochastic, geographically explicit models for
identifying observations most useful for management \citep{cunniffe2014control,parnell2017,cunniffe2015}.

\subsection{Temperature, moisture, and foliar rust biology}

Foliar infection models frequently combine thermal suitability with
wetness duration because a permissive air temperature alone does not
guarantee spore germination or penetration. Generic temperature--wetness
models provide a defensible starting point when pathogen-specific
experimental data are sparse; nevertheless, their thresholds are
hypotheses rather than transportable physiological constants
\citep{magarey2005,huber1992,magarey2005wetness}.

Direct leaf-wetness observations are difficult to standardize across
microclimates, plant canopies, and sensing geometries. Field studies
have compared sensor designs and empirical prediction systems for
leaf-wetness duration, showing that measured humidity and rain are
imperfect substitutes for the presence and persistence of free water
on foliage \citep{sentelhas2007,kim2002,kim2006}.

For \textit{Puccinia menthae}, the controlled experiments by Edwards and
coauthors provide an unusually valuable biological anchor: they
characterized infection and sporulation on peppermint at multiple
temperatures and wetness regimes and reported a temperature-dependent
latent period. Earlier field work documented the mint-rust disease cycle
and its temperature-sensitive latent period. Isolate-level comparisons
subsequently established variation in thermal responses across
host-associated strains \citep{edwards1998,beresford1987,
johnson2013menthae,beresford1982}.

The rust was also confirmed on \textit{Origanum vulgare} in Mexico,
whereas a separate 2026 study identified \textit{P. menthae} on
sweet marjoram (\textit{Origanum majorana}) in India. These are
distinct host species and studies; neither finding establishes
the presence of the pathogen in Chile
\citep{solanobaez2026,mahadevakumar2026}.

\subsection{Weather forcing, climate variability, and rust dispersal}

Plant disease is conditioned by the interaction of host, pathogen,
and environment, with temperature and water availability capable of
altering many stages of the infection cycle. Broader reviews of
climate--disease relationships warn that different pathosystems may
respond differently to the same climatic perturbation and that
climate effects are not equivalent to calibrated pathogen forecasts
\citep{garrett2006,chakraborty2011,pautasso2012}.

Regional or continental patterns of inoculum arrival can differ
substantially from local neighbor-to-neighbor transmission. The
literature on aerial dispersal of plant pathogens documents both
long-range atmospheric transport and the contingent survival of spores
during transport. Long-distance trajectories and survival have been studied in several
pathosystems \citep{brown2002aerial,aylor2003}. Further work on
atmospheric transport and rust-fungus diversity emphasizes that these
processes are not represented by the short-range kernel used here
\citep{isard2005,hovmoller2023}.

The transfer of temperature-driven disease suitability models between
climate regions should therefore be considered provisional. Examples
from potato late blight show that global changes in climatic factors
need not produce a simple monotonic increase in disease risk. Such
work motivates transparent scenario comparison instead of relying
on fixed site labels or a single climate score
\citep{sparks2014,garrett2006,pautasso2012}.

\subsection{Individual-based representations and the NetLogo tradition}

Individual-based ecological modelling is useful when the state and
neighborhood of each host change through time. The ecological
agent-based literature has progressively emphasized formal description,
process scheduling, testable mechanisms, and explicit assumptions;
our model is presented in this spirit rather than as an unexamined
visual demonstration \citep{zhang2020abm,grimm2006,grimm2010}.

NetLogo provides an established platform for developing and
visualizing local interaction rules. Its use here was limited to an
earlier exploratory S--I prototype; the quantitative v4 results were
produced with a separate array-based implementation in Python.
Clear identification of the platform and model generation is important
for reproducible interpretation \citep{wilensky1999,tisue2004,grimm2020}.

The original Overview--Design concepts--Details (ODD) protocol and
its subsequent updates were developed to reduce ambiguity in
individual-based simulations. Complementary TRACE documentation
and explicit separation of conceptual, technical, and empirical
validation help communicate which model features have been tested
and which remain hypotheses \citep{grimm2006,grimm2010,grimm2020,grimm2014trace,augusiak2014}.

\subsection{Global parameter screening and the limits of ranks}

Uncertainty propagation and sensitivity analysis ask related but
different questions: one concerns the dispersion of outputs under
uncertain inputs, whereas the other concerns how outputs depend
on changes in inputs. The present full-factorial design covers a
specified, discrete parameter box; it is not a variance-based
Sobol decomposition and does not represent a calibrated prior
distribution \citep{morris1991,helton2006,pianosi2016,saltelli2019}.

Latin-hypercube sampling, elementary-effects screening, and
variance-based decompositions offer alternative strategies when
computational budgets or dimensionality demand them. We describe
these methods as prior methodological foundations rather than
claiming to have implemented them in the numerical experiments
reported here \citep{mckay1979,morris1991,sobol2001,saltelli2010}.

Spearman correlation provides a rank-based monotonic association
between a parameter and a simulation response, but not an
independent causal attribution or a variance fraction. Accordingly,
we report rank correlations alongside direct comparisons of
locality rankings over parameter sets, avoiding any interpretation
of a rank statistic as a Sobol index
\citep{spearman1904,pianosi2016,saltelli2019}.

\subsection{Computational reproducibility as a scientific contribution}

Reproducible computational evidence requires more than a well-formed
analytical expression. The relationship between numerical models,
empirical reality, and validation has been discussed extensively,
and good scientific computing practices recommend preserving data,
source code, environment specifications, assumptions, and execution
instructions \citep{oreskes1994,peng2011,wilson2014,wilson2017,sandve2013}.

The final stochastic model uses numerical arrays, multidimensional
convolution, and independently seeded random number generators; its
summary plots are constructed from replicate-level trajectories.
These calculations follow a scientific Python workflow rather than
requiring the Mesa framework or invoking the NetLogo runtime.
The major libraries used have documented numerical algorithms and
reusable research-software foundations
\citep{harris2020,virtanen2020,hunter2007,peng2011}.

\section{Materials and Methods}

\subsection{Study area and meteorological data}

The study considered three INIA meteorological stations in the Putre municipality,
whose data are distributed through the Climate Services Portal of the
Direcci\'on Meteorol\'ogica de Chile (DMC)
\citep{dmc_socoroma,dmc_ticnamar,dmc_chapiquina,goykovic1995}.

\begin{table}[htbp]
\centering
\caption{Meteorological stations used in the analysis. Coordinates and altitude
are from DMC station metadata.}
\label{tab:stations}
\begin{tabular}{lcccc}
\toprule
Locality & DMC code & Latitude & Longitude & Altitude (m)\\
\midrule
Socoroma     & 180030 & $-18.263888$ & $-69.607777$ & 3077\\
Ticnamar     & 180038 & $-18.579999$ & $-69.495833$ & 3220\\
Chapiqui\~na & 180046 & $-18.389444$ & $-69.539444$ & 3300\\
\bottomrule
\end{tabular}
\end{table}

\begin{figure}[htbp]
\centering
\includegraphics[width=0.66\textwidth]{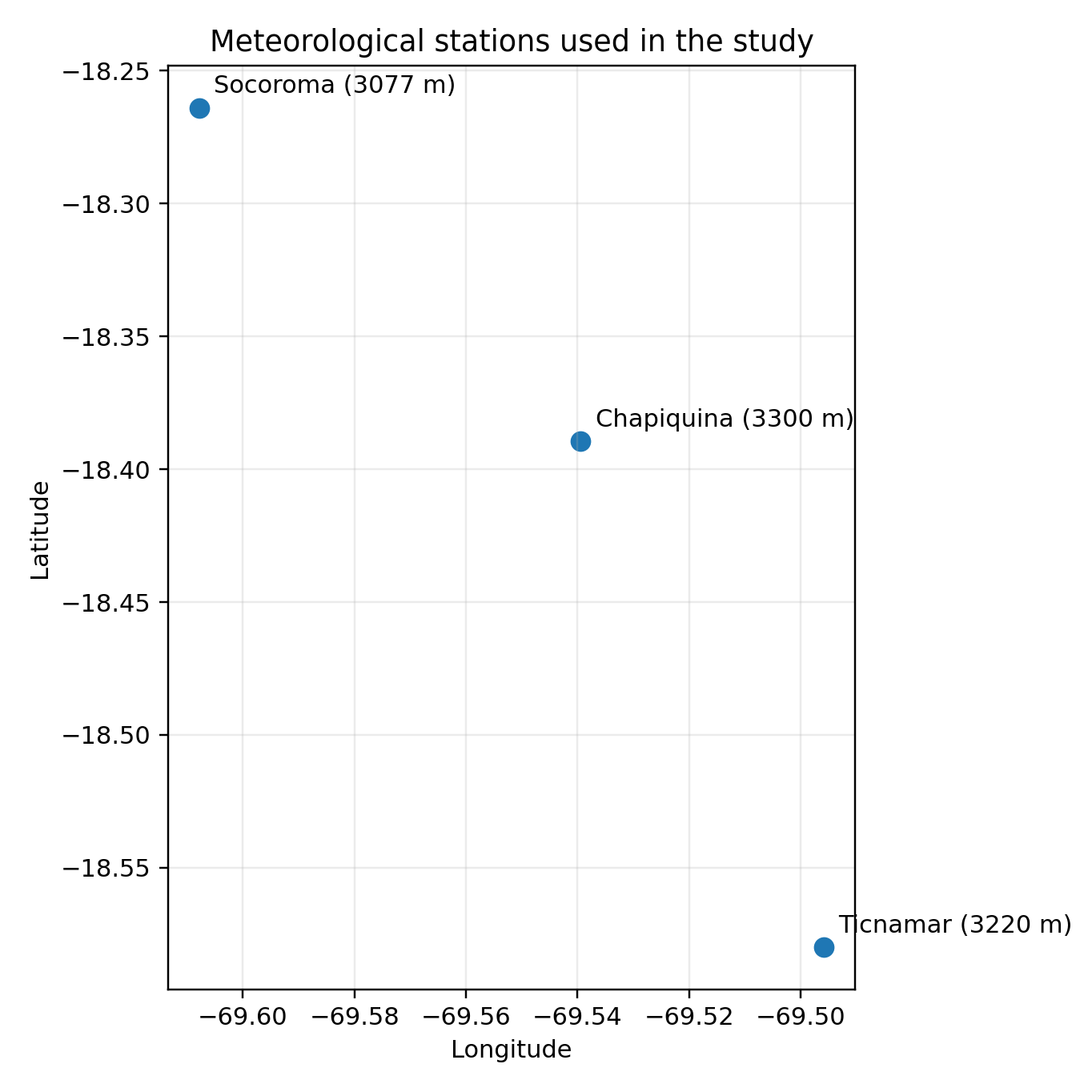}
\caption{Relative positions of the three meteorological stations used in the study.
The figure uses station coordinates reported by DMC and intentionally contains no
copyrighted satellite basemap.}
\label{fig:stations}
\end{figure}

Daily observations from 1 January 2020 through 31 December 2024 were obtained from
the DMC RE1018 product, which provides daily minimum, maximum, and mean air
temperature, mean relative humidity, precipitation, evapotranspiration, and global
solar-radiation summaries \citep{dmc_re1018}. Daily mean temperature, mean relative
humidity, and precipitation were retained as the environmental drivers used in the
epidemiological simulations. This selection was motivated by the general importance
of temperature and leaf-surface moisture for fungal infection, not by an empirical
fit of the specific response functions used here \citep{magarey2005,huber1992}.

\subsection{Meteorological quality control}

The complete interval contained 1,827 calendar days. Missing observations were
retained as missing and were not automatically interpolated. Eight physically
implausible daily mean temperature values close to $-40^\circ$C were identified at
Ticnamar between 22 and 29 February 2020 and flagged as invalid; the associated
temperature and relative-humidity entries were excluded from the core analysis.
These screening decisions are results of the present data-processing workflow,
not findings reported by DMC or by the model-documentation literature.

After quality control, the numbers of days with valid simultaneous mean temperature
and relative humidity were 1,716 for Socoroma, 1,719 for Ticnamar, and 1,757 for
Chapiqui\~na. The intersection of valid dates shared by all three stations contained
1,672 days (91.5\% of the full study interval). In 2021, all three localities had
complete core-variable coverage for all 365 days. For this reason, the first 100
days of 2021 were selected as the common benchmark simulation interval.
All counts and exclusions are derived from the present dataset and quality-control
script, whose provenance is described in the Data and code availability section.

\subsection{Spatial agent-based model}

The model description follows the overview and design-concepts approach
of the ODD framework for individual-based models
\citep{grimm2006,grimm2010,grimm2020}.

The oregano crop was represented by a two-dimensional $50\times50$ regular lattice.
At initialization, each cell was occupied by a plant with probability 0.80.
Occupied cells were assigned one of three epidemiological states,
\[
S\rightarrow E\rightarrow I,
\]
where $S$ denotes susceptible, $E$ denotes exposed/latent infection, and $I$ denotes
infectious. One percent of occupied cells were selected randomly as infectious at
the start of each realization. Each model step corresponded to one calendar day.

No recovery, crop removal, or plant-mortality process was included in the
current implementation. This is an explicit simplification made in the absence of
field-calibrated values for those transitions in our study area; neither
\citet{edwards1998} nor the generic spatial modelling literature supplies
such site-specific rates.

\subsection{Temperature suitability}

Controlled-environment experiments reported a minimum infection temperature below
$5^\circ$C, an optimum near $20^\circ$C, and a maximum near $27^\circ$C
\citep{edwards1998}. For numerical implementation, an operational lower bound
$T_{\min}=4^\circ$C was used so that suitability at $5^\circ$C remained small but
non-zero, consistent with observed infection at that temperature. The optimum and
upper bound were fixed at
\[
T_{\mathrm{opt}}=20^\circ\mathrm{C},
\qquad
T_{\max}=27^\circ\mathrm{C}.
\]

Temperature suitability was represented by
\[
f_T(T)=
\begin{cases}
0, & T\leq T_{\min},\\[4pt]
\dfrac{T-T_{\min}}{T_{\mathrm{opt}}-T_{\min}},
& T_{\min}<T\leq T_{\mathrm{opt}},\\[10pt]
\dfrac{T_{\max}-T}{T_{\max}-T_{\mathrm{opt}}},
& T_{\mathrm{opt}}<T<T_{\max},\\[10pt]
0, & T\geq T_{\max}.
\end{cases}
\]
The triangular temperature response is a modelling approximation, not a fitted
dose--response curve. The temperature ordering is motivated by
\citet{edwards1998}, and the use of provisional cardinal-temperature
assumptions is discussed by \citet{magarey2005}; neither study estimates
this exact triangular function for Chilean oregano fields.

\subsection{Moisture suitability}

Leaf-wetness duration is a direct determinant of \textit{P. menthae} infection
\citep{edwards1998}, but leaf-wetness measurements were not available for all
stations. Relative humidity and daily precipitation were therefore used as empirical
moisture proxies.

The relative-humidity component was
\[
f_H(H)=
\frac{1}{1+\exp[-(H-H_{50})/s_H]},
\]
with $s_H=7.5$. A precipitation component was defined as
\[
f_P(P)=1-\exp(-P/2),
\]
where $P$ is daily precipitation in mm. Daily moisture suitability was
\[
f_M(H,P)=\max[f_H(H),f_P(P)].
\]
This combined humidity--rain response is an ad hoc suitability proxy,
not a measured physiological relationship. In particular, the constants
$s_H=7.5$ and the precipitation scale of 2 mm are not fitted to
\textit{P. menthae} on oregano. Studies of leaf wetness document why
relative humidity and rain cannot simply be equated with leaf-wetness
duration \citep{huber1992,kim2002}. We therefore varied $H_{50}$
within the structured uncertainty experiment, a methodological choice
consistent with sensitivity-analysis principles \citep{pianosi2016}.

\subsection{Spatial infection pressure and daily infection probability}

For each susceptible plant $i$, distance-weighted infection pressure generated by
infectious plants was
\[
\Lambda_i(t)=\sum_{j\in I(t)}
\exp\left(-\frac{d_{ij}}{\lambda}\right),
\]
where $d_{ij}$ is lattice distance and $\lambda$ is the characteristic dispersal
scale. Interactions were truncated at three lattice cells. The exponential
kernel and its truncation are implementation choices, not experimentally
estimated dispersal distances for this pathogen; spatial-kernel reasoning
is well established in plant disease epidemiology
\citep{vandenbosch1999,turechek2013scale}.

The daily infection hazard was
\[
\mathcal{H}_i(t)=
\beta\,f_T(T_t)\,f_M(H_t,P_t)\,\Lambda_i(t),
\]
and the daily probability of transition $S\rightarrow E$ was
\[
p_i(t)=1-\exp[-\mathcal{H}_i(t)].
\]
This hazard-to-probability mapping follows standard stochastic epidemic modelling assumptions \citep{madden2007epidemics,cunniffe2015}.

This formulation focuses on local dispersal and omits directional and
long-distance aerial spore movement. The latter processes can be important
for fungal plant pathogens, as shown by broader aerobiological studies
\citep{brown2002aerial,aylor2003,isard2005}; their absence is a
restriction of the present code, not an assertion that they do not occur
in oregano fields.

\subsection{Temperature-dependent latent period}

Edwards et al.\ \citep{edwards1998} reported that the temperature dependence of the
latent period could be described by
\[
LP(T)=253.291\,T^{-1.056},
\]
with latent periods ranging from approximately 50 days at $5^\circ$C to about
10 days at $22^\circ$C. The relationship was used only within the experimental
temperature domain $5$--$22^\circ$C; values outside this interval were evaluated
at the nearest boundary. Independent field and laboratory studies indicate
host- and isolate-dependent latent-period responses, so the transfer of
this particular peppermint relation to oregano remains a modeling
assumption \citep{beresford1987,johnson2013menthae}.

Each exposed plant accumulated daily development,
\[
\Delta q(t)=\frac{1}{LP(T_t)},
\]
and transitioned to the infectious state when cumulative development reached
$q\geq1$. This accumulated-development algorithm is our discretization
of the temperature-dependent latent-period relation reported by
\citet{edwards1998}; it is not itself an experimentally validated
transition rule for Chilean oregano.

\subsection{Relation to the historical NetLogo prototype}
\label{sec:legacy_methods}

Before the final S--E--I formulation, an exploratory prototype
(``RoyaSocoromaModel.nlogo'', NetLogo 6.4.0) was implemented with
one potential plant per patch and only susceptible and infectious
plant states. Its code sets a patch-density slider to 78\%, inserts
three initially infectious patches, and allows propagation through
the four cardinal neighbors within Euclidean radius one. The code
contains a dead-state label, but the mortality transition is
commented out; it is therefore an S--I model in operation. These are
properties documented by inspection of the original project file,
not results reported by the general NetLogo literature.
NetLogo itself is documented by \citet{wilensky1999,tisue2004}.

\begin{table}[htbp]
\centering
\caption{Structural differences between the historical NetLogo source-rule
prototype and the Python S--E--I scenario model. These systems are
not independent calibration or validation datasets.}
\label{tab:architecture}
\begin{tabular}{p{0.27\textwidth}p{0.30\textwidth}p{0.31\textwidth}}
\toprule
Feature & NetLogo-rule prototype & Python v4 model\\
\midrule
Spatial lattice & $33\times33$ patches & $50\times50$ cells\\
Occupancy & 78\% & 80\%\\
Initial infection & Three patches & 1\% of occupied cells\\
States & $S\to I$ & $S\to E\to I$\\
Latent period & Not represented & Temperature-dependent\\
Moisture function & Hill, $H_{50}=12\%$ & Logistic plus rain, $H_{50}=80\%$ reference\\
Dispersal & Four direct neighbors & Distance kernel; radius three\\
Mortality/recovery & Disabled & Not included\\
Weather in comparison & Socoroma 2021 DMC & Same Socoroma 2021 DMC\\
Implementation evaluated & Python port of NetLogo rules & NumPy/SciPy\\
\bottomrule
\end{tabular}
\end{table}

The historical per-neighbor infection probability was specified as
\begin{equation}
 p^{\mathrm{NL}}(T,H)=r_{\max}
 \exp\!\left[-\frac{(T-T_{\mathrm{opt}})^2}{2\sigma_T^2}\right]
 \frac{(H/H_{50}^{\mathrm{NL}})^n}{1+(H/H_{50}^{\mathrm{NL}})^n},
\label{eq:netlogo}
\end{equation}
with $T_{\mathrm{opt}}=20^\circ$C, $\sigma_T=5^\circ$C,
$H_{50}^{\mathrm{NL}}=12\%$, $n=3$, and $r_{\max}=0.5$.
The low historical humidity half-saturation value should not be
mistaken for a measured biological threshold: for typical relative
humidity above 30\%, its Hill factor is already close to saturation.
This can lead to much greater per-contact infection probabilities
than the uncalibrated v4 moisture proxy in some environmental regimes,
as illustrated by Fig.~\ref{fig:legacyfunctions}. This conclusion
is derived from comparing the two implemented equations, not measured
in any of the cited laboratory studies.

To visualize the prototype without falsely claiming a new native
NetLogo execution, we reconstructed its S--I transition logic in
Python. The diagnostic uses the original $33\times33$ patch grid,
78\% occupancy, three seed infections and cardinal-neighbor
contact rule but drives it with the same independently checked
100-day Socoroma DMC 2021 weather used by the v4 benchmark.
One hundred stochastic realizations were produced. The original
NetLogo file instead loads a separate historical CSV, and the
Python and NetLogo random-number generators are different;
thus these are \emph{source-code-derived exploratory diagnostics},
not bitwise replications, native NetLogo executions, or empirical
cross-validation of v4. The importance of distinguishing model
implementation and replication is discussed in the ODD/TRACE and
computational-reproducibility literature
\citep{grimm2010,wilson2017,grimm2014trace}.

\subsection{Benchmark simulations}

The benchmark experiment used the first 100 days of 2021. Reference parameters were
\[
\beta=0.05,\qquad
H_{50}=80\%,\qquad
\lambda=1.25.
\]
For each locality, 100 Monte Carlo realizations were performed using
identical model settings and different random seeds. Primary outputs were the number
of infectious plants at day 100 and cumulative newly exposed plants.
Replicate-level uncertainty is reported descriptively, in keeping with
general stochastic-simulation and uncertainty-analysis practice
\citep{madden2007epidemics,helton2006}.

\subsection{Parameter-uncertainty analysis}

A structured parameter sweep was used to evaluate robustness to uncertain
epidemiological parameters:
\[
\beta\in\{0.025,0.05,0.10,0.15\},
\]
\[
H_{50}\in\{70,80,90\}\%,
\]
and
\[
\lambda\in\{0.75,1.25,2.0\}.
\]
The full factorial design contained 36 parameter combinations. Twenty stochastic
replicates were performed for each combination and each locality, producing
\[
36\times20\times3=2160
\]
simulations. Mean cumulative new exposures were used as the primary response.
Parameter influence was summarized with Spearman rank correlations between each
parameter and the mean response across the grid. Site-ranking robustness was
assessed by recording which locality had the largest mean cumulative incidence for
each parameter combination. This is a structured global parameter sweep, not a formal Sobol variance decomposition \citep{sobol2001,saltelli2010,pianosi2016}.

\subsection{Monte Carlo uncertainty of locality rankings}
\label{sec:mc_ranking_methods}

The frequency with which a locality leads the 36-scenario parameter grid
is not a probability of field-level disease risk. To quantify a distinct
source of uncertainty, namely Monte Carlo error in the within-scenario
ranking, we reanalyzed the existing replicate-level outputs without changing
the simulation model. For a fixed parameter vector $\theta$ and locality
$\ell$, let $Y_{\ell,\theta,r}$ denote the number of newly exposed plants
accumulated during the 100-day run with replicate index $r=1,\ldots,20$.
We compared the replicate means $\overline Y_{\ell,\theta}$ and the
pairwise differences
\[
D_{\ell m,\theta} = \overline Y_{\ell,\theta}-\overline Y_{m,\theta}.
\]

Identical replicate indices correspond to the same random-number seed
within each parameter combination across the three climate scenarios.
We therefore used a \emph{paired nonparametric bootstrap}: for every
parameter combination, we resampled with replacement 20 replicate indices,
keeping the three locality outcomes together. A total of 12,000 paired
bootstrap draws per combination were generated with analysis seed 20261110,
following the general bootstrap resampling principle of \citet{efron1979bootstrap}.
For each contrast, its percentile interval was calculated from the 2.5th
and 97.5th percentiles of the 12,000 resampled differences.
For each draw, we also recorded which locality had the largest resampled
mean, allocating equal fractional credit if the maximum was tied.
The resulting winner frequency measures \emph{conditional numerical ranking
stability}, not an epidemiological probability or a posterior distribution
on parameters. As a methodological sensitivity check, we also drew
12,000 bootstrap samples with replicate indices independently resampled
across the three localities (separate random seed 20261111). This ignores
the positive cross-locality correlation induced by common random numbers
and generally produces more conservative measures of the numerical
separation among the mean responses.

All intervals are exploratory and unadjusted for multiple comparisons.
They condition on the fixed climate inputs, model architecture and selected
parameter grid; they do not measure model-structure uncertainty, uncertainty
in biological parameter values, or sampling uncertainty from field disease
observations. Twenty runs per configuration can be insufficient to resolve
small mean differences, particularly when many combinations are examined.


\subsection{Monte Carlo convergence and computational precision}
\label{sec:mc_convergence_methods}

To assess whether the factorial sweep's original 20 replications per parameter
set provided numerically stable expectations and locality rankings, we ran an
independent convergence experiment using the same S--E--I implementation and
2021 100-day meteorological inputs. Seven parameter configurations were chosen
to represent the reference scenario, low-incidence near ties, moderate near ties,
strong separation, and high-incidence near ties. For each configuration and
locality, 500 new realizations were evaluated with documented random seeds,
yielding $7\times3\times500=10{,}500$ additional simulations. The analysis used
nested prefixes $N\in\{20,50,100,200,500\}$ of the same random-seed streams.
This design evaluates Monte Carlo precision conditional on a fixed model and
weather sequence; it is not a convergence analysis of the spatial grid size or
an empirical validation of the model.

For each prefix, we estimated the sample mean $\overline Y_N$, its standard
error $s_N/\sqrt{N}$, and the approximate 95\% Monte Carlo interval
\[
\overline Y_N\ \pm\ t_{N-1,0.975}\,\frac{s_N}{\sqrt{N}}.
\]
Because a common seed index was assigned across sites within a scenario,
we additionally estimated the stability of the highest-mean locality by
paired bootstrap resampling of complete seed-index triplets. As a more
conservative comparison, independent bootstrap resampling of each locality's
replicates was also conducted. Each method used 3,000 bootstrap resamples per
prefix and configuration. Bootstrap winner frequencies quantify computational
ranking precision only; they do not describe the probability of disease
in a real oregano field.

\section{Results}

\subsection{Benchmark weather forcing}

\begin{figure}[htbp]
\centering
\includegraphics[width=0.90\textwidth]{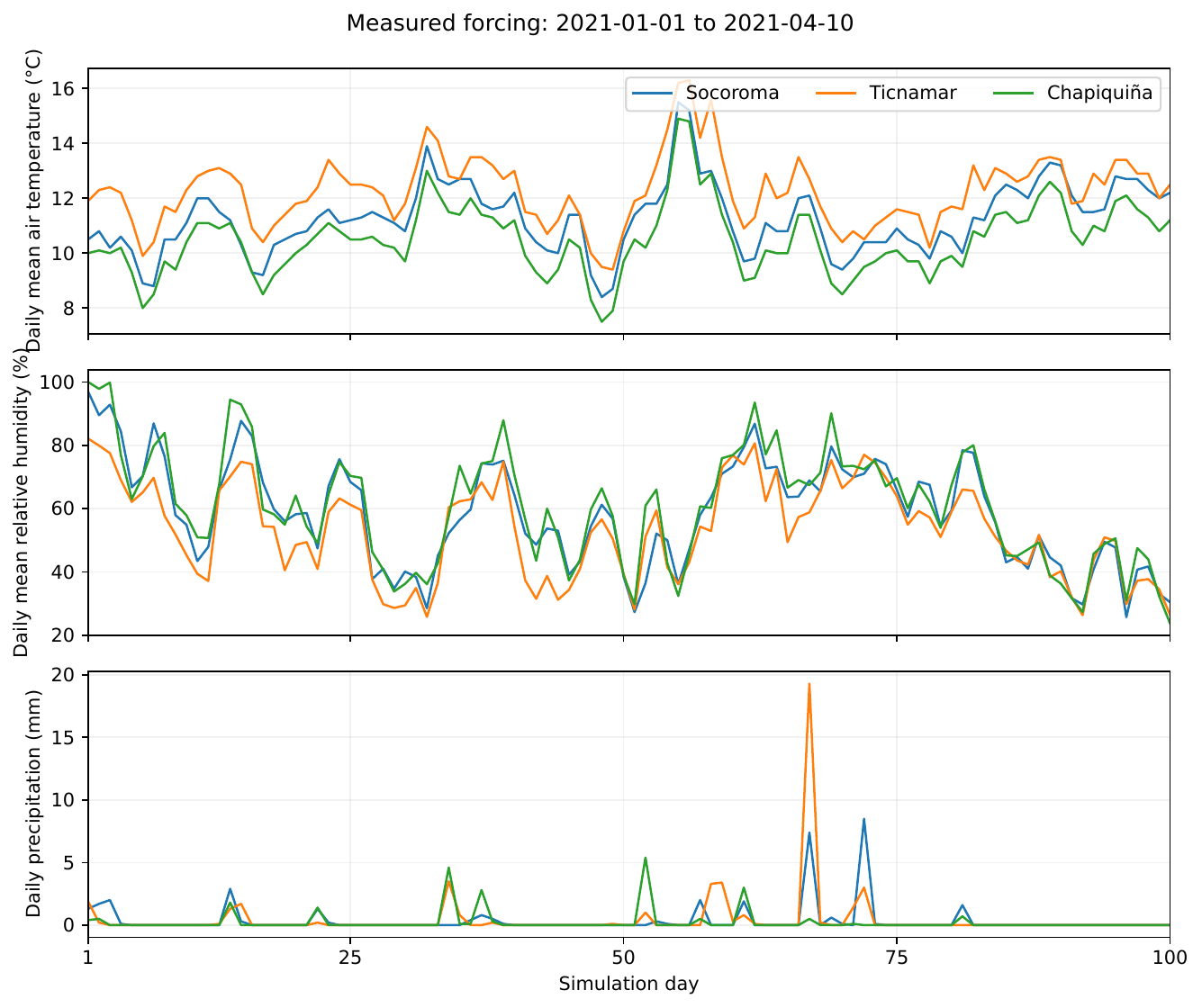}
\caption{Daily measured forcing used for all 100 days of the 2021
scenario experiment: temperature, relative humidity and precipitation.
All three panels terminate at day 100. The benchmark period contains
complete precipitation records at all three stations.}
\label{fig:climate}
\end{figure}

The observed 100-day forcing differed across stations (Fig.~\ref{fig:climate}).
Chapiqui\~na had mean temperature $10.50^\circ$C and relative humidity
$60.64\%$, Socoroma $11.25^\circ$C and $58.45\%$, and Ticnamar
$12.24^\circ$C and $53.18\%$. Total precipitation was 22.2, 34.2,
and 42.8 mm, respectively. The joint effects of the temperature,
humidity and precipitation time series are filtered through the
nonlinear infection functions and cannot be inferred from the station
means alone. The numerical summaries were computed from the DMC
observations in this study (Fig.~\ref{fig:climate}); the general biological
motivation for temperature--moisture interactions follows
\citet{magarey2005,huber1992}.

\subsection{Benchmark simulations}

Under the reference parameterization, Chapiqui\~na had the largest mean number of
infectious plants at day 100, followed by Socoroma and Ticnamar
(Table~\ref{tab:benchmark}). However, the 95\% simulation intervals overlapped
substantially among localities.

\begin{table}[htbp]
\centering
\caption{Benchmark results after 100 simulated days in 2021. Parentheses contain
the 2.5th and 97.5th percentiles across 100 Monte Carlo realizations.}
\label{tab:benchmark}
\begin{tabular}{lcc}
\toprule
Locality & Infectious plants at day 100 & Cumulative new exposures\\
\midrule
Chapiqui\~na & 74.82 (60.00--98.10) & 58.41 (41.48--85.53)\\
Socoroma      & 71.42 (52.48--98.53) & 52.30 (34.00--79.53)\\
Ticnamar      & 66.39 (49.95--82.53) & 47.13 (30.43--63.53)\\
\bottomrule
\end{tabular}
\end{table}

\begin{figure}[htbp]
\centering
\includegraphics[width=0.86\textwidth]{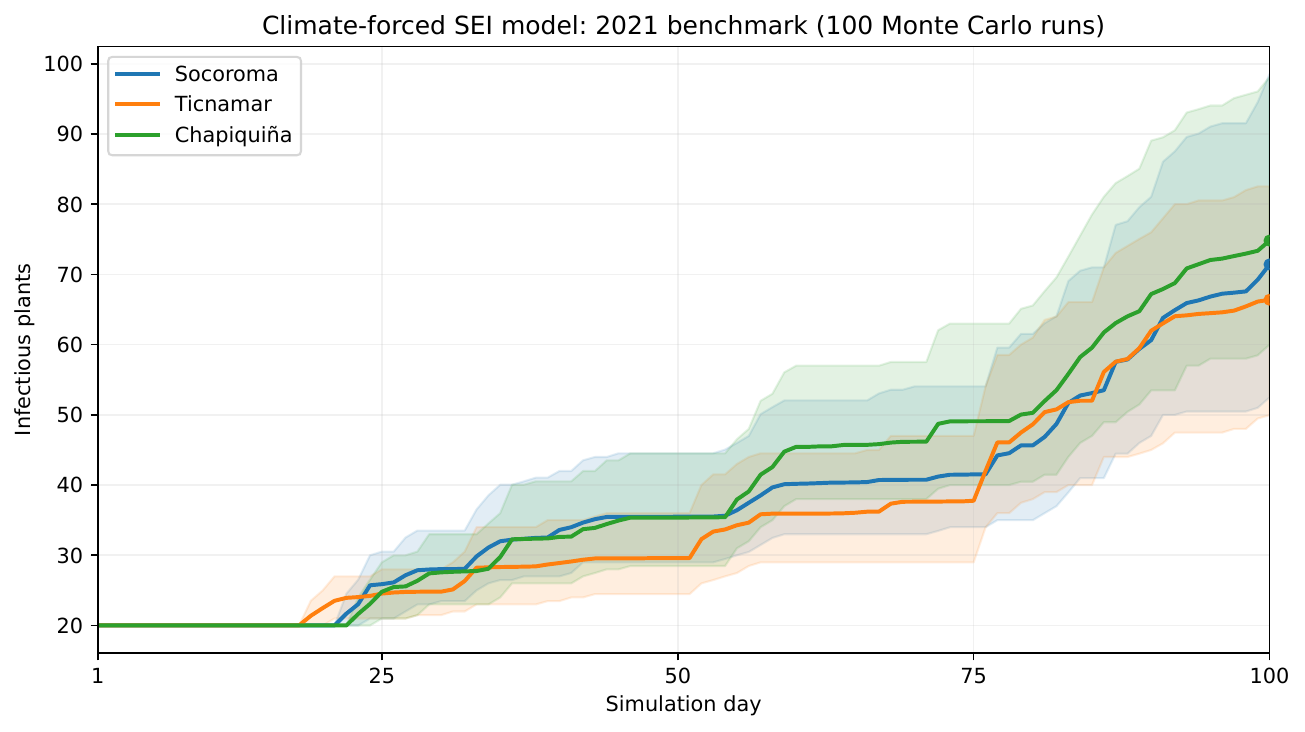}
\caption{Mean number of infectious plants during the 100-day 2021 benchmark.
Shaded regions indicate the 2.5th--97.5th percentile simulation interval across
100 Monte Carlo realizations. Curves, uncertainty bands and end-point markers terminate exactly at day 100.}\label{fig:benchmark}
\end{figure}

\begin{figure}[htbp]
\centering
\includegraphics[width=0.96\textwidth]{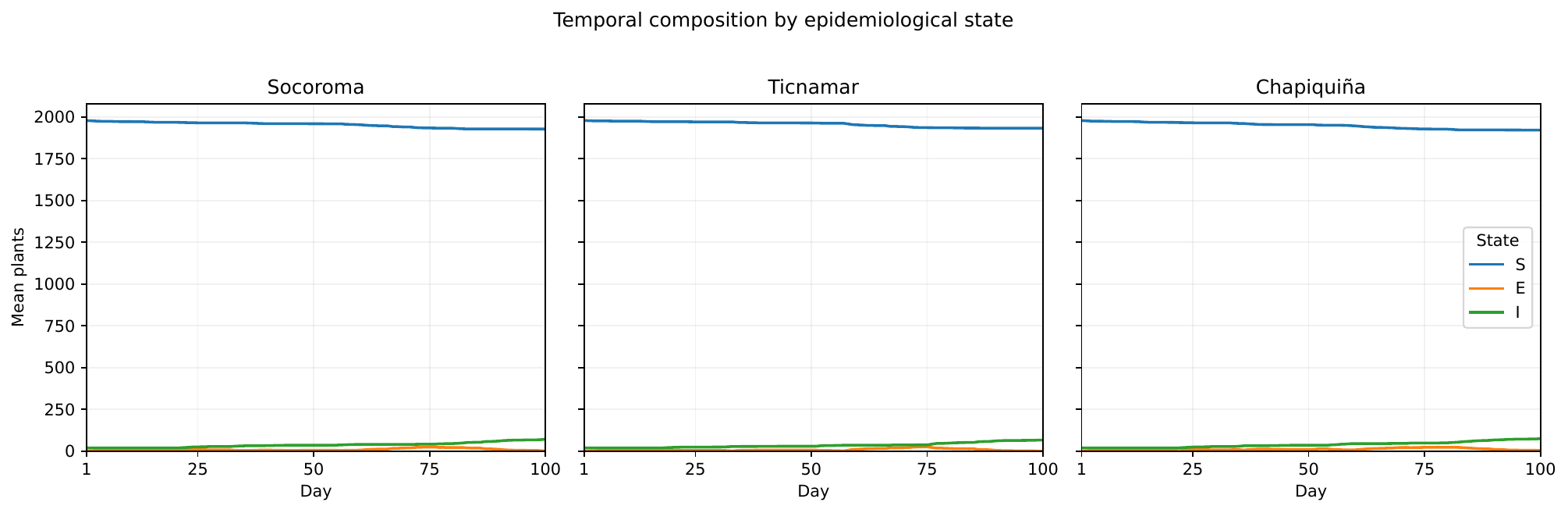}
\caption{Mean susceptible ($S$), exposed ($E$), and infectious ($I$)
plant populations over 100 stochastic simulations for each locality.
The counts are mutually exclusive; mortality and recovery are not modelled.
All trajectories end at day 100.}
\label{fig:seicomposition}
\end{figure}

The state-level trajectories (Fig.~\ref{fig:seicomposition}) clarify the
mechanism behind the final infectious counts. Some newly infected plants
remain in the exposed class before becoming infectious because their
development depends on the daily temperature sequence. The distinct
$E$ class is missing from the older NetLogo S--I prototype. These statements
follow directly from the state-transition rules and the simulated time series;
\citet{edwards1998} provides the biological motivation for including a
latent period, but does not validate the resulting site-specific curves.

The reported 2.5th--97.5th percentile bands describe dispersion of
stochastic outcomes conditional on the reference parameters. Their overlap
is descriptive and does not itself test the difference between locality
means. No pairwise statistical test against independent field epidemic
data was performed; accordingly, the simulations cannot establish a
validated geographic risk ordering.

\subsection{Parameter influence}

Transmission intensity $\beta$ showed the strongest monotonic association with mean
cumulative incidence across all three localities, with Spearman correlations of
0.684--0.691. The dispersal scale $\lambda$ was second, with correlations of
0.593--0.603. The humidity-response threshold $H_{50}$ had a weaker negative association
($\rho=-0.347$ to $-0.377$; Table~\ref{tab:sensitivity}).
The coefficients are our calculations on the discrete full-factorial grid.
Spearman correlation describes rank association, not an independent
causal effect or variance share
\citep{spearman1904,pianosi2016,saltelli2019}.

\begin{table}[htbp]
\centering
\caption{Spearman rank correlations between model parameters and mean cumulative
new exposures across the structured parameter sweep.}
\label{tab:sensitivity}
\begin{tabular}{lccc}
\toprule
Locality & $\beta$ & $H_{50}$ & $\lambda$\\
\midrule
Socoroma      & 0.684 & -0.377 & 0.593\\
Ticnamar      & 0.691 & -0.347 & 0.603\\
Chapiqui\~na  & 0.691 & -0.364 & 0.596\\
\bottomrule
\end{tabular}
\end{table}

\begin{figure}[htbp]
\centering
\includegraphics[width=0.78\textwidth]{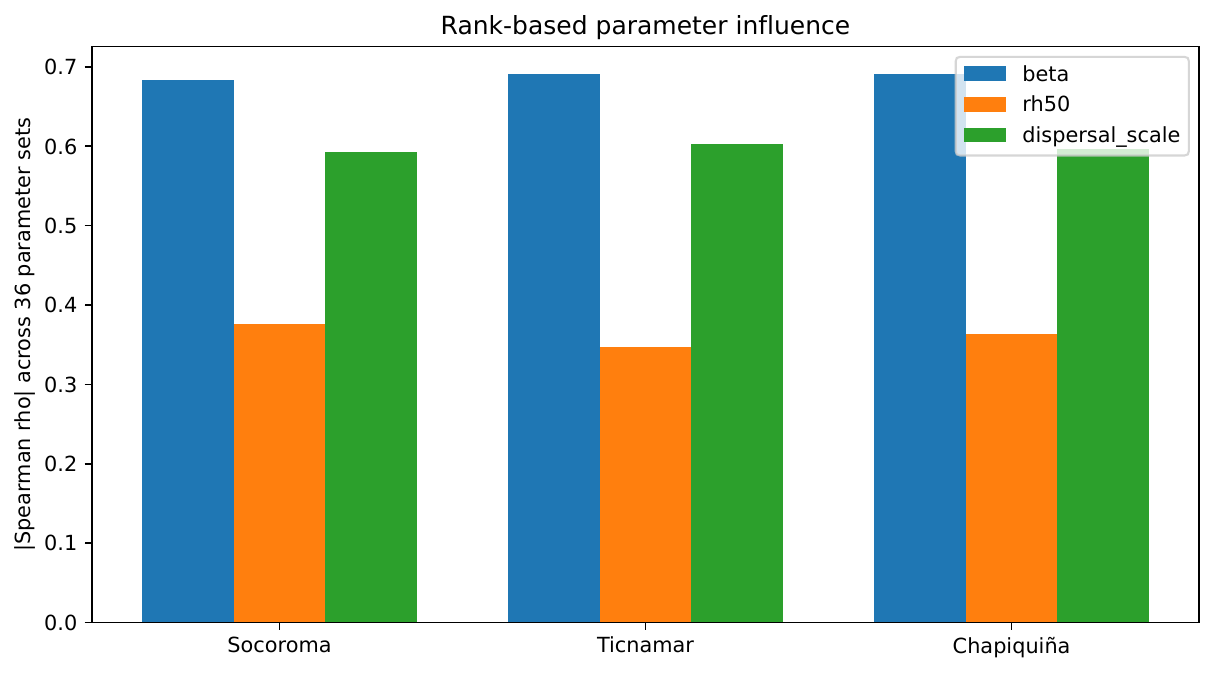}
\caption{Absolute Spearman rank correlation between uncertain model parameters and
mean cumulative incidence.}
\label{fig:importance}
\end{figure}

\subsection{Robustness of locality ranking}

\begin{figure}[htbp]
\centering
\includegraphics[width=0.68\textwidth]{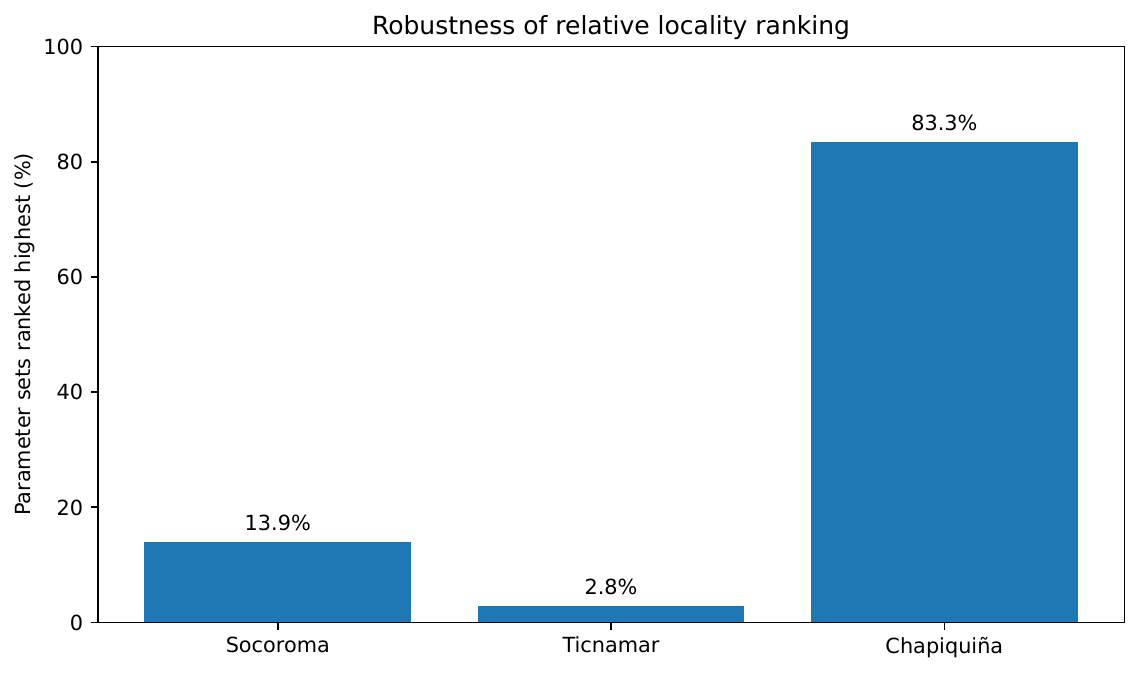}
\caption{Percentage of parameter combinations for which each locality produced the
largest mean cumulative incidence.}
\label{fig:ranking}
\end{figure}

The identity of the locality with the highest mean cumulative incidence changed
across the parameter space. Chapiqui\~na ranked first in 30 of 36 combinations
(83.3\%), Socoroma in 5 combinations (13.9\%), and Ticnamar in 1 combination
(2.8\%). Thus, Chapiqui\~na was the most frequent high-incidence scenario under the
tested model structure, but the ranking was not invariant to the selected
parameter combinations (Fig.~\ref{fig:ranking}). This ranking counts
the largest replicate-mean incidence at each setting; it does not
quantify uncertainty in pairwise rankings within individual settings,
and it should not be read as a probability that a given field is at
higher risk. The general need to communicate model uncertainty is
supported by \citet{helton2006,grimm2014trace}.

\subsection{Numerical uncertainty in the within-scenario ranking}
\label{sec:mc_ranking_results}

\begin{figure}[H]
\centering
\includegraphics[width=0.93\textwidth]{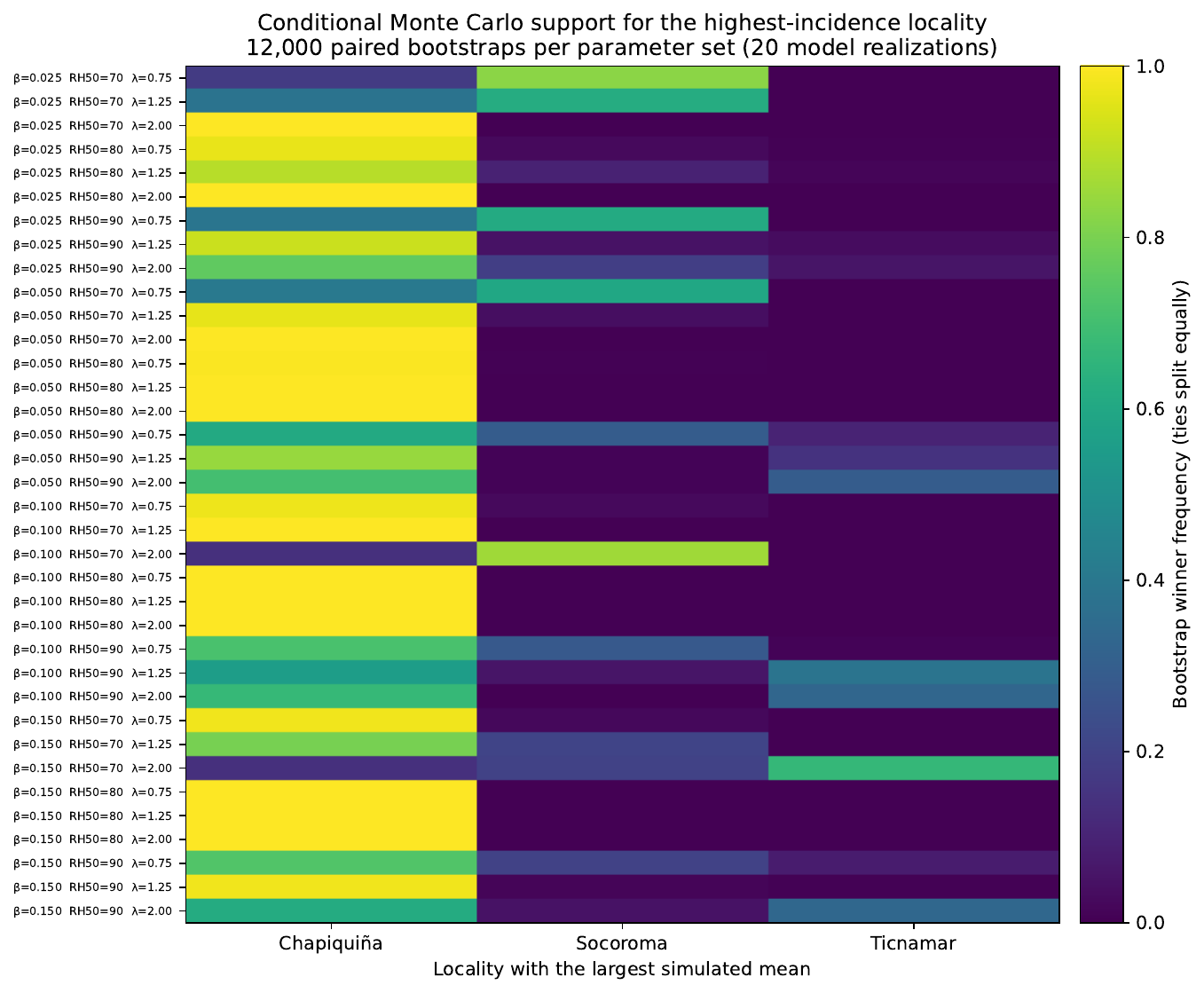}
\caption{Conditional frequency of each locality attaining the largest
bootstrap-resampled cumulative mean at day 100. There are 36 specified
parameter settings (rows), three localities (columns), and 12,000 paired
bootstrap resamples of 20 same-seed realizations for each row. Ties split
credit equally. Colors quantify Monte Carlo ranking stability conditional
on the chosen model, not the probability of higher disease risk in the field.}
\label{fig:bootstrap_rank}
\end{figure}

The 36 parameter-grid winners reported above were determined using only
20 stochastic runs per locality and setting. The paired-bootstrap analysis
shows that Chapiqui\~na's nominal lead in 30 settings was supported by a
winner frequency of at least 95\% in only 18 settings (Fig.~\ref{fig:bootstrap_rank}).
No parameter set led by Socoroma or Ticnamar reached that same 95\%
threshold. Thus, 18 of the 36 fixed parameter settings have an
insufficiently stable leading locality under the paired-resampling criterion.
When matched seeds were ignored and site streams were resampled independently,
only seven parameter settings reached the 95\% winner-support threshold,
all led by Chapiqui\~na. The dependence on resampling design highlights
numerical ambiguity and should not be interpreted as equal field risks.

Pairwise mean comparisons reveal a more nuanced picture than overlapping
marginal simulation intervals (Table~\ref{tab:pairwise_uncertainty}).
For example, Chapiqui\~na exceeded Socoroma in the observed replicate
mean in 31 of 36 settings, but only 17 settings had an unadjusted
95\% paired-bootstrap interval for their mean difference lying wholly
above zero. Nineteen intervals included zero. The corresponding counts
for Chapiqui\~na versus Ticnamar were 35 nominal positive differences
and 25 intervals wholly above zero.

\begin{table}[htbp]
\centering
\caption{Monte Carlo mean-difference diagnostics over 36 fixed parameter
sets. Intervals are unadjusted paired-bootstrap percentile intervals and
do not refer to observed disease differences in Chilean fields.}
\label{tab:pairwise_uncertainty}
\begin{tabular}{lrrrr}
\toprule
Contrast & Positive mean & CI $>0$ & CI $<0$ & CI includes 0\\
\midrule
Chapiqui\~na -- Socoroma & 31 & 17 & 0 & 19\\
Chapiqui\~na -- Ticnamar & 35 & 25 & 0 & 11\\
Socoroma -- Ticnamar & 30 & 19 & 0 & 17\\
\bottomrule
\end{tabular}
\end{table}

Under the reference parameter combination within the \emph{20-run
sensitivity subset}, the differences in accumulated new exposures were
4.65 plants for Chapiqui\~na minus Socoroma (paired-bootstrap 95\%
interval [1.40, 7.95]), 12.25 for Chapiqui\~na minus Ticnamar
([7.90, 17.05]), and 7.60 for Socoroma minus Ticnamar ([4.40, 11.05]).
For comparison, an independently resampled interval for Chapiqui\~na minus
Socoroma under the same reference setting was [-2.70, 12.05], which includes
zero despite the narrower, common-seed paired interval excluding zero.
These 20-run means differ slightly from those estimated with the
independent 100-run reference benchmark, because the two ensembles have
different replicate counts and seed conventions.
The overlap of two \emph{marginal predictive intervals} in
Fig.~\ref{fig:benchmark} should not be mistaken for a formal test of
whether a \emph{paired difference between means} differs from zero.

\begin{figure}[H]
\centering
\includegraphics[width=0.90\textwidth]{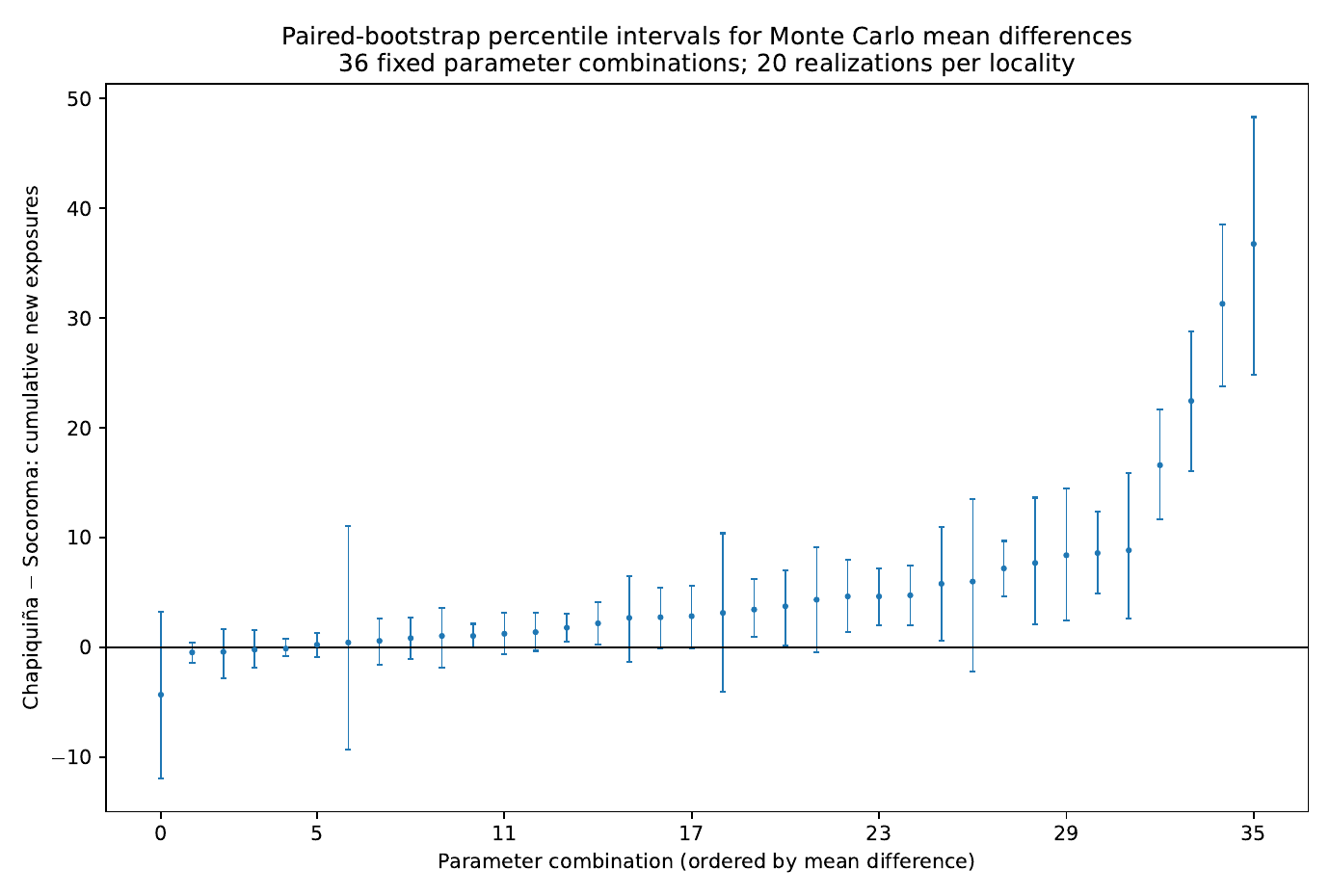}
\caption{Mean difference in cumulative new exposures, Chapiqui\~na minus
Socoroma, for all 36 parameter settings ordered by estimated difference.
Vertical bars are 95\% paired-bootstrap percentile intervals for Monte Carlo
error in the mean difference; the zero line marks a change of ranking.
These intervals are exploratory and not multiplicity-adjusted.}
\label{fig:bootstrap_pairwise}
\end{figure}

\subsection{Exploratory behaviour inherited from NetLogo}
\label{sec:legacy_results}

\begin{figure}[htbp]
\centering
\includegraphics[width=0.95\textwidth]{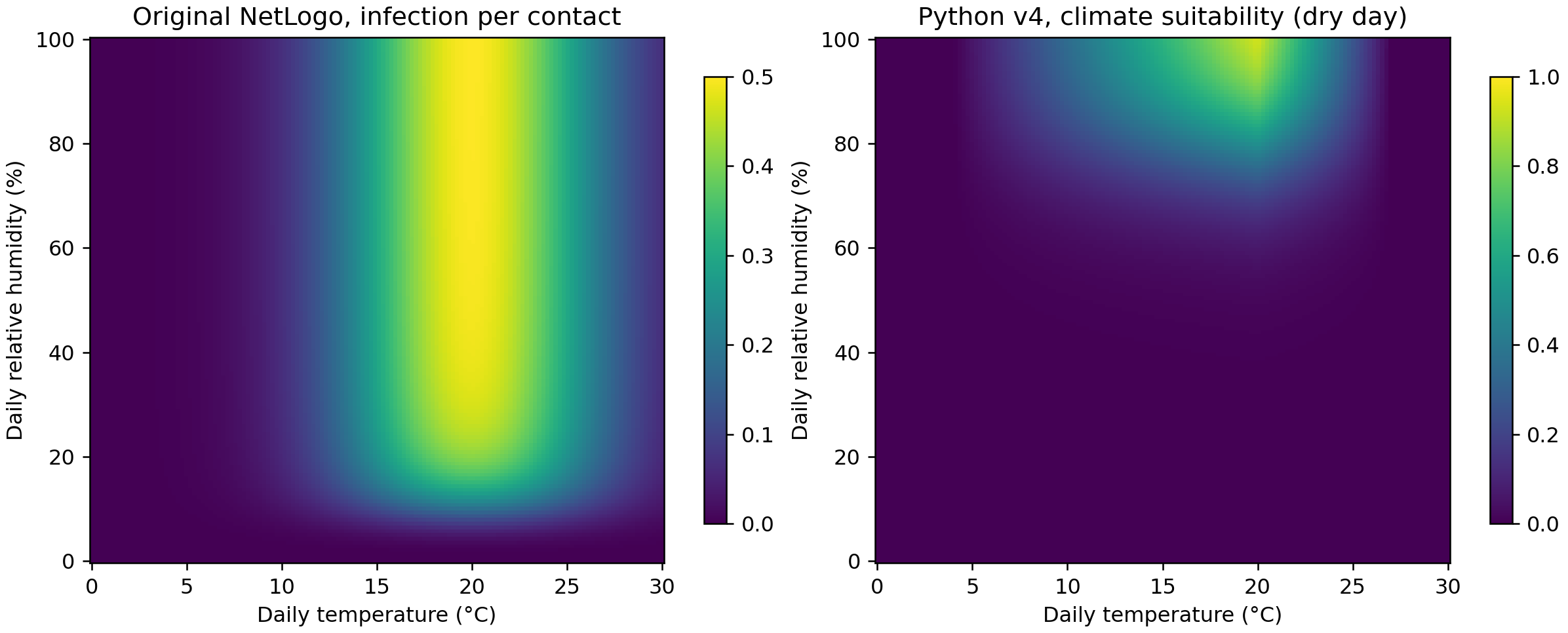}
\caption{Comparison of the environmental response functions implemented
in the legacy NetLogo code (left) and the current Python v4 formulation
on a dry day (right). Different vertical scales are intentional: the
left surface is a per-neighbor infection probability, while the right
surface is a dimensionless suitability index. The panels should not
be interpreted as two calibrated estimates of the same quantity.}
\label{fig:legacyfunctions}
\end{figure}

The historical NetLogo model and the current Python model encode
fundamentally different infection mechanisms. Figure~\ref{fig:legacyfunctions}
shows that the NetLogo Hill function is already near saturation at
moderate relative humidity, whereas the dry-day v4 logistic response
is small below its illustrative $80\%$ threshold. These are
\emph{two model assumptions}, not two independently measured
physiological response curves. Consequently, site rankings and
absolute case counts obtained with the older rules cannot be
carried forward without re-analysis. This difference follows from
comparing the current and historical algorithms, not from a published
comparison experiment. The broader requirement to track model design
changes is discussed by \citet{grimm2014trace}.

\begin{figure}[htbp]
\centering
\includegraphics[width=0.98\textwidth]{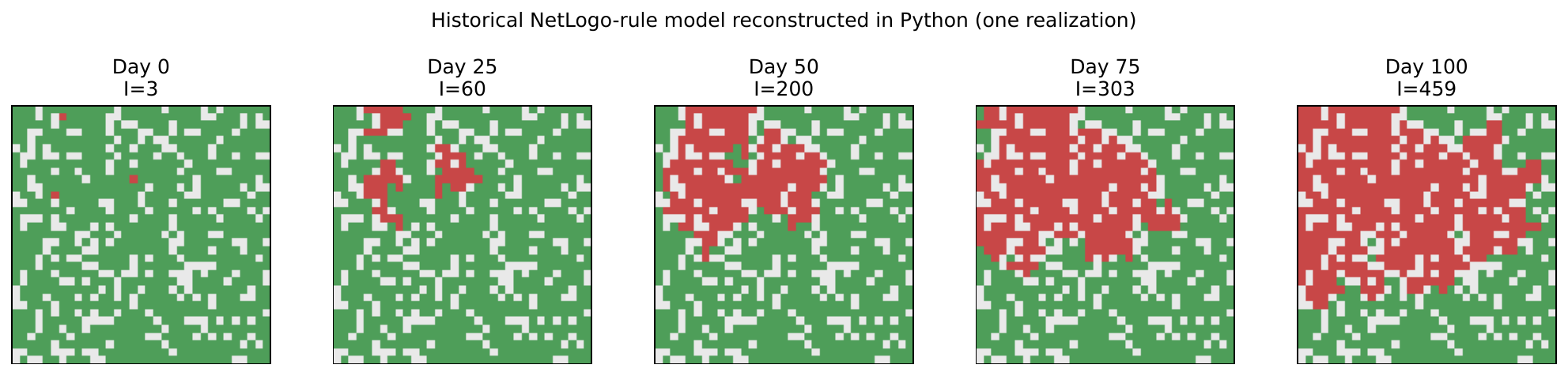}
\caption{Snapshots from one illustrative Python reconstruction of
NetLogo source-code rules (random seed 20260903) under Socoroma
2021 daily weather at days
0, 25, 50, 75, and 100. These are not screenshots from the NetLogo
application and are not output of the v4 S--E--I model.}
\label{fig:netlogosnap}
\end{figure}

The source-rule port illustrates how localized contacts can produce
spatially clustered infection patches over time (Fig.~\ref{fig:netlogosnap}).
Green patches denote susceptible plants, red patches infectious
plants, and light cells unoccupied sites. Unlike the new S--E--I
model, new infections become infectious immediately and can
transmit on the next daily tick. The sequence is provided to
interpret the historical implementation, not to claim direct
observation of a field epidemic. The figure comes solely from the
reconstructed source-rule experiment described in
Section~\ref{sec:legacy_methods}; general ABM literature motivates
such spatial diagnostics \citep{grimm2006,zhang2020abm}.

\begin{figure}[htbp]
\centering
\includegraphics[width=0.83\textwidth]{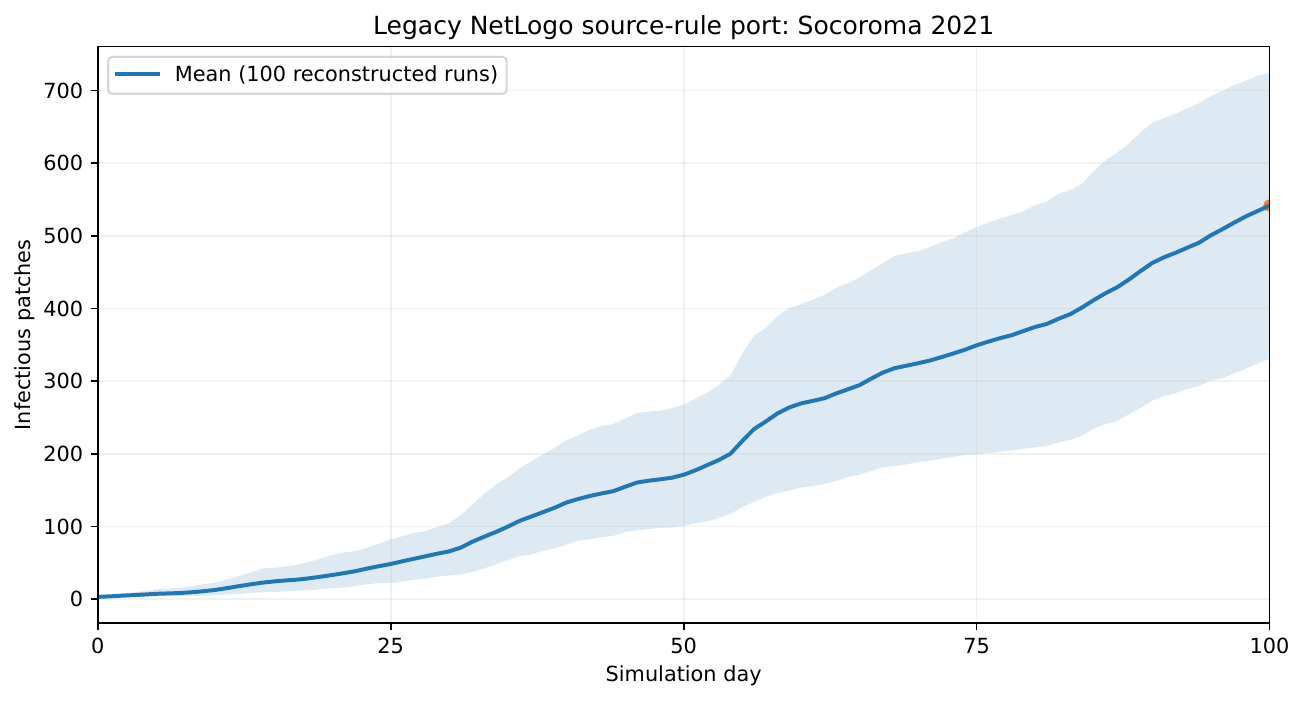}
\caption{Exploratory S--I prototype progression in the 33-by-33
NetLogo-rule reconstruction using Socoroma 2021 daily weather.
Solid line: mean of 100 runs; shading: 2.5th--97.5th percentiles.
The curve ends precisely at day 100 and is not an independent validation
of the Python v4 S--E--I outcomes.}
\label{fig:netlogocurve}
\end{figure}

Across 100 exploratory realizations of the NetLogo-rule port,
the mean number of infectious patches at day 100 was 541.53
(2.5th--97.5th percentiles: 330.60--724.35;
Fig.~\ref{fig:netlogocurve}). The count should not be equated
with the v4 mean of 71.4 infectious plants for Socoroma because
the prototype uses a smaller grid, three rather than approximately
20 initial infections, immediate infectiousness and a distinct
humidity response. Its high incidence instead demonstrates the
sensitivity of mechanistic interpretation to model architecture
and the importance of tracing assumptions across versions.
The mean day-100 port count corresponds to about 64\% of the
roughly 849 occupied patches in the old grid, but it is not an
estimate of observed field prevalence or a controlled ablation
of one epidemiological process. The numerical counts derive solely
from the source-rule reconstruction and are displayed in
Fig.~\ref{fig:netlogocurve}, rather than being quantities reported
by methodological references.

\subsection{Monte Carlo convergence of the simulated incidence}
\label{sec:mc_convergence_results}

\begin{figure}[htbp]
\centering
\includegraphics[width=0.88\textwidth]{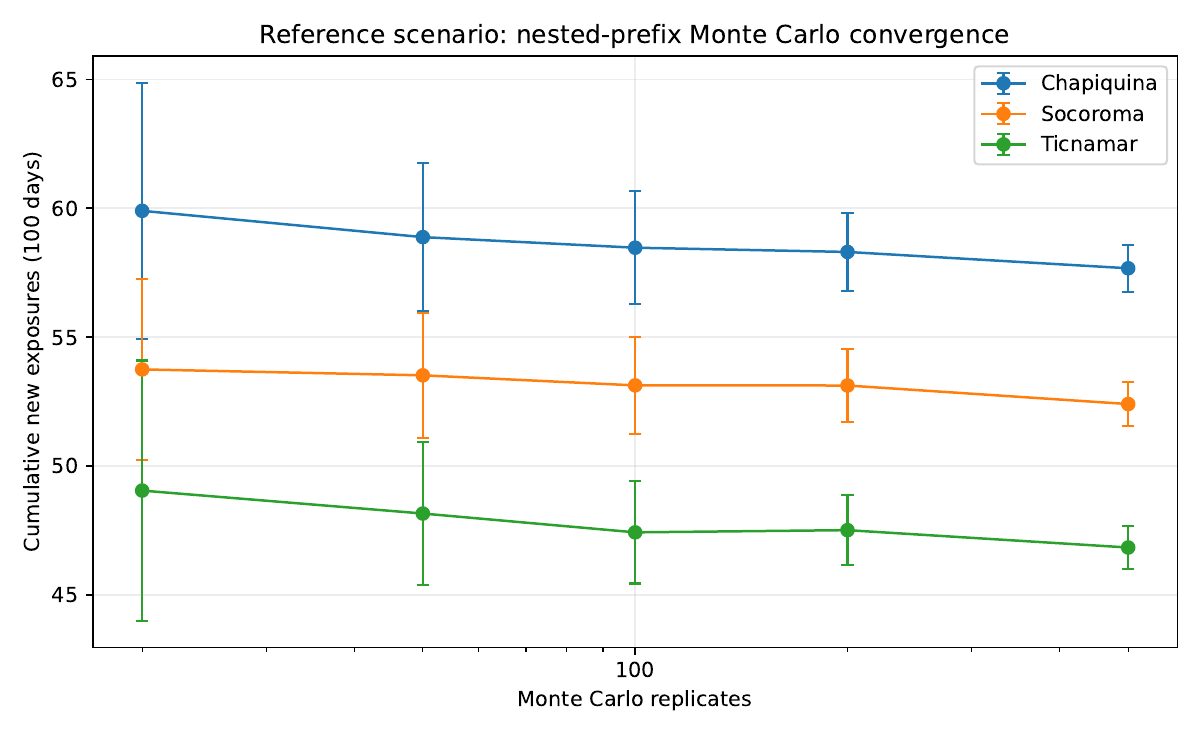}
\caption{Convergence of cumulative new exposures for the reference 2021
scenario as Monte Carlo replication increases. Markers show nested-prefix
means and bars give approximate 95\% Monte Carlo intervals for the mean.
The simulation duration remains fixed at 100 days in all cases.}
\label{fig:mc_convergence}
\end{figure}

The 10,500-run convergence experiment showed a substantial reduction in
Monte Carlo error with increasing replicate count. For the reference parameter
configuration, the means of cumulative new exposures at $N=500$ were
$57.67$ for Chapiqui\~na, $52.41$ for Socoroma, and $46.84$ for Ticnamar,
with approximate 95\% Monte Carlo half-widths $0.91$, $0.86$, and $0.84$,
respectively (Fig.~\ref{fig:mc_convergence}). Corresponding relative
half-widths were below 1.8\% for all three localities. These new runs
use a separate random-seed stream, so their estimates need not equal
those of the original 100-replicate benchmark or 20-replicate factorial sweep.

\begin{figure}[htbp]
\centering
\includegraphics[width=0.96\textwidth]{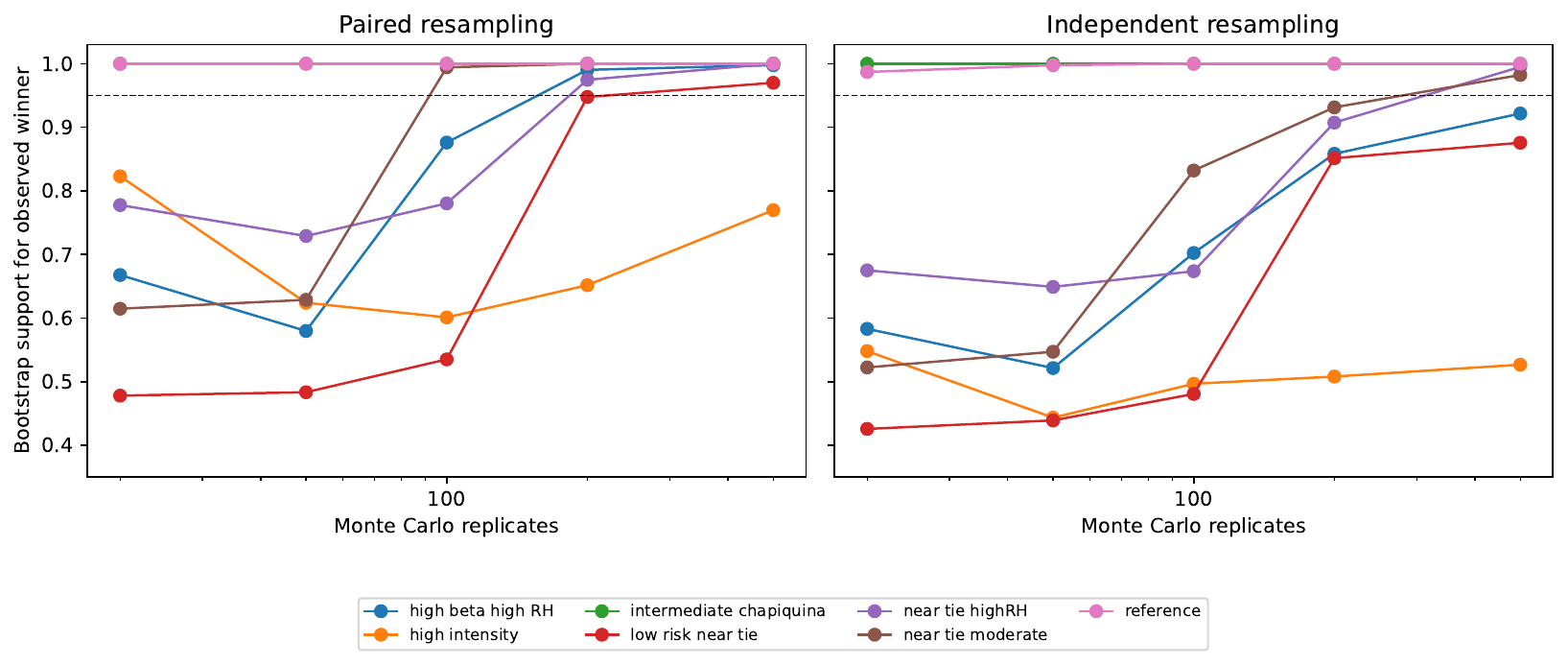}
\caption{Monte Carlo ranking stability for seven representative fixed
parameter configurations. Left: paired bootstrap using common seed
indices; right: independently resampled locality replicates. The dashed
line marks 95\% computational support for the observed winner. These
seven cases were selected to assess convergence and must not be
interpreted as a full 36-scenario re-estimation of ranking frequencies.}
\label{fig:mc_ranking}
\end{figure}

Importantly, the precision of an individual locality's mean is not
identical to the precision of a \emph{ranking}. Across the seven
configurations, paired-bootstrap support of at least 95\% for the
sample-leading locality occurred in 2 of 7 cases at $N=20$, 5 of 7
at $N=200$, and 6 of 7 at $N=500$. When sites were independently
resampled, the corresponding counts were 2, 2, and 4, respectively.
In a high-incidence near-tie configuration
($\beta=0.15$, $H_{50}=70\%$, $\lambda=2.0$), the sample leader
changed from Chapiqui\~na at $N=20$ to Socoroma at $N=100$ and
remained Socoroma at $N=500$, but with only 0.53 independent-bootstrap
support for that ordering. Thus, 20 replicates are not uniformly sufficient
for reliable ranking, and some parameter configurations remain effectively
tied even after 500 runs (Fig.~\ref{fig:mc_ranking}).

\section{Discussion}

This study developed a spatially explicit climate-driven framework for exploring
potential \textit{P. menthae} epidemic dynamics in oregano-growing areas of northern
Chile. The revised analysis differs fundamentally from the earlier exploratory
version of the project because it uses daily meteorological observations, removes
atmospheric pressure as an unvalidated infection multiplier, and represents a
temperature-dependent exposed period.

\subsection{What the transition from NetLogo to Python contributes}

The NetLogo prototype helped reveal how neighbor-to-neighbor
contacts generate heterogeneous infection patches, a principle
long recognized in spatial plant disease epidemiology. However,
its immediate S--I transitions and nearly saturated moisture
response could amplify infection even under relatively low
humidity. The current S--E--I model extends this conceptual work
by treating latent development explicitly and feeding the model
with quality-controlled daily station observations
\citep{vanderplank1965,madden2007epidemics,edwards1998,grimm2020}.

The ported NetLogo trajectories are useful for model-history
analysis, not for parameter estimation or formal verification.
Consistent with TRACE and ODD practice, we retain them separately
so that the effect of changing structural assumptions is not
conflated with a change in geographic conditions or model
implementation language \citep{grimm2014trace,grimm2020,augusiak2014}.

\subsection{Reference-parameter scenarios and geographic comparison}

The benchmark simulations placed Chapiqui\~na above Socoroma and Ticnamar in mean
epidemic size, but their marginal stochastic intervals overlapped strongly.
The structured parameter sweep placed Chapiqui\~na first in 30 of 36 fixed
parameter combinations; however, the paired-bootstrap follow-up indicates
that this apparent lead met a 95\% Monte Carlo ranking-stability threshold
in only 18 combinations; this number decreased to seven when ignoring
the common-seed pairing. For the other scenarios, a change in the leading
locality can arise from numerical variation at fixed parameters.
Therefore the ranking is conditional on both epidemiological assumptions
and the finite Monte Carlo replication budget; it cannot be interpreted
as a calibrated field-risk classification.

The sensitivity results indicate that transmission intensity and dispersal are more
influential than the tested humidity-response threshold. This is consistent with the
importance of spatial scale, heterogeneity, and inoculum movement in plant disease
epidemiology \citep{turechek2013scale,shaw2014,vandenbosch1999}. Parameterized spatial models can be especially
useful for identifying the biological quantities that most need empirical estimation
\citep{cunniffe2014control,cunniffe2015,parnell2017}. For the present system, field measurements of infection
efficiency and effective dispersal distance are therefore high priorities.

Temperature and moisture remain biologically important drivers. Experimental work
on peppermint showed that \textit{P. menthae} infection and latent-period duration
change substantially with temperature and that successful infection requires a
minimum leaf-wetness period \citep{edwards1998}. Reviews and measurement
studies explain why canopy surface wetness and ambient humidity are distinct
observables \citep{huber1992,kim2002}. The present model uses daily mean
relative humidity and precipitation only as proxies because direct leaf-wetness
measurements were unavailable. This simplification is a major reason why the model
should be treated as a scenario-analysis tool rather than a predictive disease model.

The recent confirmation of \textit{P. menthae} on
\textit{O. vulgare} in Mexico strengthens the biological relevance of the
target pathosystem \citep{solanobaez2026}. The 2026 report from India
extends the host context to sweet marjoram (\textit{O. majorana}), a related
but different species; it does not justify identical thermal or
transmission parameters \citep{mahadevakumar2026,johnson2013menthae}.
Neither the Mexican nor the Indian study demonstrates that the pathogen
occurs in the Chilean study sites. Surveillance and local pathogen
identification would be required before claiming such occurrence.
A future field campaign should therefore combine repeated spatial
disease surveys with morphological and molecular pathogen identification before
attempting local calibration.

Several additional limitations remain. The model uses a regular lattice rather than
measured planting geometry, does not represent directional wind or long-distance
spore dispersal, and omits recovery, defoliation, crop removal, and mortality.
Furthermore, the operational lower thermal bound of $4^\circ$C was selected only to
implement the experimentally reported statement that the minimum infection
temperature is below $5^\circ$C; this lower threshold should itself be tested when
additional biological data become available. Finally, the uncertainty analysis is a
structured factorial sweep rather than a formal variance-based decomposition; the next iteration should assess leaf-wetness and parameter structural uncertainty using a formal screening or variance-based procedure \citep{morris1991,sobol2001,saltelli2010,pianosi2016}.

Despite these limitations, the model provides a reproducible computational framework
that directly identifies the next empirical steps required for improvement:
(i) confirm pathogen identity in local oregano fields; (ii) measure leaf-wetness
duration; (iii) estimate infection efficiency under field conditions; (iv) quantify
effective short-range and wind-driven dispersal; and (v) collect spatially explicit
epidemic-incidence time series for independent calibration and validation.
These priorities arise from the model's identifiable gaps; more generally,
model evaluation and sampling design are discussed by
\citet{grimm2014trace,parnell2017,oreskes1994}.


\subsection{Numerical precision and interpretation of the parameter sweep}

The supplementary convergence experiment demonstrates that the number
of replications needed to estimate a locality's expected epidemic
size may be smaller than the number needed to distinguish two closely
spaced expected sizes. At $N=500$, reference-scenario Monte Carlo
confidence limits were relatively narrow, yet selected high-incidence
scenarios still lacked stable ranking under independently resampled
replicates. Therefore the 30/36 first-place frequency from the
original factorial sweep should be treated as a descriptive result
of a low-replication design, rather than as an accurately converged
probability of geographic vulnerability. Future full-factorial
sweeps should increase the number of independent replicates,
particularly in parameter regions exhibiting small pairwise margins.
The seven-case convergence experiment does not replace a complete
36-combination, higher-replication sensitivity analysis, nor does
it address uncertain epidemiological calibration or crop conditions.

\section{Conclusions}

A climate-driven stochastic agent-based model was developed to explore potential
\textit{Puccinia menthae} epidemic scenarios in three oregano-growing localities in
northern Chile. Using quality-controlled daily meteorological observations, the model
showed that epidemic outcomes are strongly controlled by transmission intensity and
spatial dispersal. Chapiqui\~na produced the largest mean cumulative incidence in
83.3\% of the tested parameter combinations, but only 18 of 36 settings
supported that lead with at least 95\% paired-bootstrap winner frequency;
under independently resampled scenarios only seven achieved this threshold.
The ranking was not invariant to
epidemiological uncertainty and benchmark simulation intervals overlapped.

The supplementary convergence experiment showed that 20 Monte Carlo replicates can be inadequate for distinguishing nearly tied localities; even 500 realizations did not always resolve the highest-incidence scenario. The original 36-case rankings are consequently descriptive and require higher-replication confirmation.

The results therefore should not be interpreted as validated disease forecasts or as
evidence of \textit{P. menthae} occurrence in the Chilean study sites. The principal
contribution is instead a transparent scenario-analysis framework that integrates
daily climate, pathogen biology, spatial spread, stochastic uncertainty, and
explicit data-quality control. Established standards for documenting and
evaluating such models are described by
\citet{grimm2020,peng2011,wilson2017}.
Field calibration of transmission, leaf wetness, and dispersal would be
necessary before investigating a locally validated decision-support
application \citep{parnell2017,augusiak2014}.

\section*{Data and code availability}

The source code, reproducibility documentation, selected simulation-derived
outputs, and Monte Carlo convergence results are permanently archived as
version 1.0.0 on Zenodo under DOI
\href{https://doi.org/10.5281/zenodo.24142228}{10.5281/zenodo.24142228}
\citep{saez2026oregano_software}. The concept DOI for all archived software
versions is \href{https://doi.org/10.5281/zenodo.24142225}{10.5281/zenodo.24142225}.
The development repository is available at
\url{https://github.com/rope00/SIR-ROYA/tree/oregano-software-v1.0.0-release-candidate/preprint-2026}.

Daily meteorological observations used as model forcing were retrieved
from the Direcci\'on Meteorol\'ogica de Chile (DMC) Climate Services Portal
(RE1018) for INIA stations \citep{dmc_re1018}. The Zenodo deposit does not
redistribute DMC/INIA station observations, which must be retrieved from
the original provider subject to its applicable terms. Consequently, full
numerical reproduction of the weather-forced experiments also requires
obtaining the corresponding daily records and applying the documented
quality-control steps. The original Python code is licensed under the MIT
License, and original model-derived results and figures are licensed under
Creative Commons Attribution 4.0 International (CC BY 4.0), with these
licenses scoped as documented in the software archive. The archive is a
software and simulation-output deposit, not an independent field-validation
dataset.

\section*{License and reuse}

Copyright \textcopyright\ 2026 Nicol\'as S\'aez. This preprint's original
text, original figures, and original simulation results are licensed under
Creative Commons Attribution 4.0 International (CC BY 4.0):
\url{https://creativecommons.org/licenses/by/4.0/}.
Original Python software is separately released under the MIT License;
see the \texttt{preprint-2026/code/LICENSE} file of the public repository.
These grants do not apply to external cited works, third-party photographs,
or meteorological records controlled by DMC/INIA. The author retains
copyright in the licensed original materials.

\section*{Author contributions}

Nicol\'as S\'aez: conceptualization of the computational research,
mathematical methodology, software implementation, formal analysis,
stochastic simulations, visualization, interpretation of model outputs,
and preparation and revision of the manuscript.

\section*{Acknowledgements}

The author thanks Germ\'an Sep\'ulveda for directing the original field
project and Germ\'an Sep\'ulveda and Mabel Arismendi for their field
visits and photographic documentation of oregano plants exhibiting
rust-like symptoms in the Andean foothills of northern Chile. Their
observations and the request to investigate meteorological determinants
provided the motivation for the subsequent physical-mathematical and
computational modeling study. Field observations and photographs are
not treated as morphological or molecular confirmation of
\textit{Puccinia menthae} in Chile.

The author acknowledges the Direcci\'on Meteorol\'ogica de Chile for public
access to climate information and INIA as the station network associated
with the meteorological observations used in this study.

\bibliographystyle{plainnat}
\bibliography{references}

\begin{thebibliography}{62}
\providecommand{\natexlab}[1]{#1}
\providecommand{\url}[1]{\texttt{#1}}
\expandafter\ifx\csname urlstyle\endcsname\relax
  \providecommand{\doi}[1]{doi: #1}\else
  \providecommand{\doi}{doi: \begingroup \urlstyle{rm}\Url}\fi

\bibitem[Augusiak et~al.(2014)Augusiak, Van~den Brink, and Grimm]{augusiak2014}
Jacqueline Augusiak, Paul~J. Van~den Brink, and Volker Grimm.
\newblock Merging validation and evaluation of ecological models to
  {evaludation}: A review of terminology and a practical approach.
\newblock \emph{Ecological Modelling}, 280:\penalty0 117--128, 2014.
\newblock \doi{10.1016/j.ecolmodel.2013.11.009}.

\bibitem[Aylor(2003)]{aylor2003}
Donald~E. Aylor.
\newblock Spread of plant disease on a continental scale: role of aerial
  dispersal of pathogens.
\newblock \emph{Ecology}, 84:\penalty0 1989--1997, 2003.
\newblock \doi{10.1890/01-0619}.

\bibitem[Beresford(1982)]{beresford1982}
R.~M. Beresford.
\newblock Races of mint rust ({Puccinia menthae} pers.) on cultivated
  peppermint and other hosts in new zealand.
\newblock \emph{New Zealand Journal of Agricultural Research}, 25\penalty0
  (3):\penalty0 431--434, 1982.
\newblock \doi{10.1080/00288233.1982.10417908}.

\bibitem[Beresford and Mulholland(1987)]{beresford1987}
R.~M. Beresford and R.~I. Mulholland.
\newblock Mint rust on cultivated peppermint in canterbury: disease cycle and
  control by flaming.
\newblock \emph{New Zealand Journal of Experimental Agriculture}, 15\penalty0
  (2):\penalty0 229--233, 1987.
\newblock \doi{10.1080/03015521.1987.10425564}.

\bibitem[Brown and Hovm{\o}ller(2002)]{brown2002aerial}
James K.~M. Brown and Mogens~S. Hovm{\o}ller.
\newblock Aerial dispersal of pathogens on the global and continental scales
  and its impact on plant disease.
\newblock \emph{Science}, 297:\penalty0 537--541, 2002.
\newblock \doi{10.1126/science.1072678}.

\bibitem[Chakraborty and Newton(2011)]{chakraborty2011}
S.~Chakraborty and A.~C. Newton.
\newblock Climate change, plant diseases and food security: an overview.
\newblock \emph{Plant Pathology}, 60:\penalty0 2--14, 2011.
\newblock \doi{10.1111/j.1365-3059.2010.02411.x}.

\bibitem[Cunniffe et~al.(2014)Cunniffe, Laranjeira, Neri, DeSimone, and
  Gilligan]{cunniffe2014control}
Nik~J. Cunniffe, Francisco~F. Laranjeira, Franco~M. Neri, R.~Erik DeSimone, and
  Christopher~A. Gilligan.
\newblock Cost-effective control of plant disease when epidemiological
  knowledge is incomplete: modelling bahia bark scaling of citrus.
\newblock \emph{PLoS Computational Biology}, 10:\penalty0 e1003753, 2014.
\newblock \doi{10.1371/journal.pcbi.1003753}.

\bibitem[Cunniffe et~al.(2015)Cunniffe, Koskella, Metcalf, Parnell, Gottwald,
  and Gilligan]{cunniffe2015}
Nik~J. Cunniffe, Britt Koskella, C.~Jessica~E. Metcalf, Stephen Parnell, Tim~R.
  Gottwald, and Christopher~A. Gilligan.
\newblock Thirteen challenges in modelling plant diseases.
\newblock \emph{Epidemics}, 10:\penalty0 6--10, 2015.
\newblock \doi{10.1016/j.epidem.2014.06.002}.

\bibitem[{Direcci{\'o}n Meteorol{\'o}gica de
  Chile}(n.d.{\natexlab{a}})]{dmc_chapiquina}
{Direcci{\'o}n Meteorol{\'o}gica de Chile}.
\newblock Station metadata: Chapiqui{\~n}a, station code 180046.
\newblock
  \url{https://climatologia.meteochile.gob.cl/application/informacion/fichaDeEstacion/180046},
  n.d.{\natexlab{a}}.
\newblock Station metadata; accessed 9 November 2026.

\bibitem[{Direcci{\'o}n Meteorol{\'o}gica de
  Chile}(n.d.{\natexlab{b}})]{dmc_re1018}
{Direcci{\'o}n Meteorol{\'o}gica de Chile}.
\newblock {RE1018}: Informe climatol{\'o}gico mensual con datos diarios.
\newblock
  \url{https://climatologia.meteochile.gob.cl/application/requerimiento/producto/RE1018},
  n.d.{\natexlab{b}}.
\newblock Climate Services Portal; accessed 9 November 2026.

\bibitem[{Direcci{\'o}n Meteorol{\'o}gica de
  Chile}(n.d.{\natexlab{c}})]{dmc_socoroma}
{Direcci{\'o}n Meteorol{\'o}gica de Chile}.
\newblock Station metadata: Socoroma, station code 180030.
\newblock
  \url{https://climatologia.meteochile.gob.cl/application/informacion/fichaDeEstacion/180030},
  n.d.{\natexlab{c}}.
\newblock Station metadata; accessed 9 November 2026.

\bibitem[{Direcci{\'o}n Meteorol{\'o}gica de
  Chile}(n.d.{\natexlab{d}})]{dmc_ticnamar}
{Direcci{\'o}n Meteorol{\'o}gica de Chile}.
\newblock Station metadata: Ticnamar, station code 180038.
\newblock
  \url{https://climatologia.meteochile.gob.cl/application/informacion/fichaDeEstacion/180038},
  n.d.{\natexlab{d}}.
\newblock Station metadata; accessed 9 November 2026.

\bibitem[Edwards et~al.(1998)Edwards, Parbery, Taylor, and
  Halloran]{edwards1998}
J.~Edwards, D.~G. Parbery, P.~A. Taylor, and G.~M. Halloran.
\newblock Assessment of infection and sporulation processes of {Puccinia
  menthae} on peppermint in controlled conditions.
\newblock \emph{Australian Journal of Agricultural Research}, 49:\penalty0
  1125--1132, 1998.
\newblock \doi{10.1071/A98022}.

\bibitem[Efron(1979)]{efron1979bootstrap}
Bradley Efron.
\newblock Bootstrap methods: Another look at the jackknife.
\newblock \emph{The Annals of Statistics}, 7\penalty0 (1):\penalty0 1--26,
  1979.
\newblock \doi{10.1214/aos/1176344552}.

\bibitem[Garrett et~al.(2006)Garrett, Dendy, Frank, Rouse, and
  Travers]{garrett2006}
K.~A. Garrett, S.~P. Dendy, E.~E. Frank, M.~N. Rouse, and S.~E. Travers.
\newblock Climate change effects on plant disease: genomes to ecosystems.
\newblock \emph{Annual Review of Phytopathology}, 44:\penalty0 489--509, 2006.
\newblock \doi{10.1146/annurev.phyto.44.070505.143420}.

\bibitem[Goykovic(1995)]{goykovic1995}
Vitelio Goykovic.
\newblock El cultivo del or{\'e}gano ({Origanum vulgare} l.) en la
  precordillera de la provincia de {Parinacota}.
\newblock \emph{Idesia}, 14\penalty0 (1):\penalty0 43--52, 1995.
\newblock URL
  \url{https://bibliotecadigital.infor.cl/handle/20.500.12220/32957}.

\bibitem[Grimm et~al.(2006)Grimm, Berger, Bastiansen, et~al.]{grimm2006}
Volker Grimm, Uta Berger, Finn Bastiansen, et~al.
\newblock A standard protocol for describing individual-based and agent-based
  models.
\newblock \emph{Ecological Modelling}, 198:\penalty0 115--126, 2006.
\newblock \doi{10.1016/j.ecolmodel.2006.04.023}.

\bibitem[Grimm et~al.(2010)Grimm, Berger, DeAngelis, Polhill, Giske, and
  Railsback]{grimm2010}
Volker Grimm, Uta Berger, Donald~L. DeAngelis, J.~Gary Polhill, Jarl Giske, and
  Steve~F. Railsback.
\newblock The {ODD} protocol: A review and first update.
\newblock \emph{Ecological Modelling}, 221:\penalty0 2760--2768, 2010.
\newblock \doi{10.1016/j.ecolmodel.2010.08.019}.

\bibitem[Grimm et~al.(2014)Grimm, Augusiak, Focks, et~al.]{grimm2014trace}
Volker Grimm, Jacqueline Augusiak, Andreas Focks, et~al.
\newblock Towards better modelling and decision support: Documenting model
  development, testing, and analysis using {TRACE}.
\newblock \emph{Ecological Modelling}, 280:\penalty0 129--139, 2014.
\newblock \doi{10.1016/j.ecolmodel.2014.01.018}.

\bibitem[Grimm et~al.(2020)Grimm, Railsback, Vincenot, et~al.]{grimm2020}
Volker Grimm, Steven~F. Railsback, Christian~E. Vincenot, et~al.
\newblock The {ODD} protocol for describing agent-based and other simulation
  models: a second update to improve clarity, replication, and structural
  realism.
\newblock \emph{Journal of Artificial Societies and Social Simulation},
  23:\penalty0 7, 2020.
\newblock \doi{10.18564/jasss.4259}.

\bibitem[Harris et~al.(2020)Harris, Millman, van~der Walt, et~al.]{harris2020}
Charles~R. Harris, K.~Jarrod Millman, Stefan~J. van~der Walt, et~al.
\newblock Array programming with {NumPy}.
\newblock \emph{Nature}, 585:\penalty0 357--362, 2020.
\newblock \doi{10.1038/s41586-020-2649-2}.

\bibitem[Helton et~al.(2006)Helton, Johnson, Sallaberry, and
  Storlie]{helton2006}
J.~C. Helton, J.~D. Johnson, C.~J. Sallaberry, and C.~B. Storlie.
\newblock Survey of sampling-based methods for uncertainty and sensitivity
  analysis.
\newblock \emph{Reliability Engineering and System Safety}, 91:\penalty0
  1175--1209, 2006.
\newblock \doi{10.1016/j.ress.2005.11.017}.

\bibitem[Hovm{\o}ller et~al.(2023)Hovm{\o}ller, Thach, and
  Justesen]{hovmoller2023}
Mogens~S. Hovm{\o}ller, Tine Thach, and Annemarie~F. Justesen.
\newblock Global dispersal and diversity of rust fungi in the context of plant
  health.
\newblock \emph{Current Opinion in Microbiology}, 71:\penalty0 102243, 2023.
\newblock \doi{10.1016/j.mib.2022.102243}.

\bibitem[Huber and Gillespie(1992)]{huber1992}
L.~Huber and T.~J. Gillespie.
\newblock Modeling leaf wetness in relation to plant disease epidemiology.
\newblock \emph{Annual Review of Phytopathology}, 30:\penalty0 553--577, 1992.
\newblock \doi{10.1146/annurev.py.30.090192.003005}.

\bibitem[Hunter(2007)]{hunter2007}
John~D. Hunter.
\newblock Matplotlib: A 2d graphics environment.
\newblock \emph{Computing in Science and Engineering}, 9:\penalty0 90--95,
  2007.
\newblock \doi{10.1109/MCSE.2007.55}.

\bibitem[{Instituto de Desarrollo Agropecuario}(2022)]{indap2022}
{Instituto de Desarrollo Agropecuario}.
\newblock Cooperativa oro verde incorpora t{\'e}cnicas agroecol{\'o}gicas de
  manejo en el cultivo del or{\'e}gano en la precordillera de putre.
\newblock
  \url{https://www.indap.gob.cl/noticias/cooperativa-oro-verde-incorpora-tecnicas-agroecologicas-de-manejo-en-el-cultivo-del},
  2022.
\newblock Institutional note, 12 September 2022.

\bibitem[{Instituto Nacional de Propiedad Industrial}(n.d.)]{inapi_oregano}
{Instituto Nacional de Propiedad Industrial}.
\newblock Or{\'e}gano de la precordillera de putre: Indicaci{\'o}n
  geogr{\'a}fica.
\newblock
  \url{https://inapi.cl/sello-de-origen/productos-registrados-y-en-proceso/norte-grande},
  n.d.
\newblock Official institutional page, accessed 9 November 2026.

\bibitem[Isard et~al.(2005)Isard, Gage, Comtois, and Russo]{isard2005}
Scott~A. Isard, Stuart~H. Gage, Paul Comtois, and Joseph~M. Russo.
\newblock Principles of the atmospheric pathway for invasive species applied to
  soybean rust.
\newblock \emph{BioScience}, 55:\penalty0 851--861, 2005.
\newblock \doi{10.1641/0006-3568(2005)055[0851:POTAPF]2.0.CO;2}.

\bibitem[Johnson and Cummings(2013)]{johnson2013menthae}
Dennis~A. Johnson and Thomas~F. Cummings.
\newblock Effects of temperature on rust development on mint infected with
  strains of {Puccinia menthae}.
\newblock \emph{Canadian Journal of Plant Pathology}, 35\penalty0 (4):\penalty0
  469--475, 2013.
\newblock \doi{10.1080/07060661.2013.843593}.

\bibitem[Kim et~al.(2002)Kim, Taylor, Gleason, and Koehler]{kim2002}
K.~S. Kim, S.~E. Taylor, M.~L. Gleason, and K.~J. Koehler.
\newblock Model to enhance site-specific estimation of leaf wetness duration.
\newblock \emph{Plant Disease}, 86:\penalty0 179--185, 2002.
\newblock \doi{10.1094/PDIS.2002.86.2.179}.

\bibitem[Kim et~al.(2006)Kim, Gleason, and Taylor]{kim2006}
K.~S. Kim, M.~L. Gleason, and S.~E. Taylor.
\newblock Forecasting site-specific leaf wetness duration for input to
  disease-warning systems.
\newblock \emph{Plant Disease}, 90:\penalty0 650--656, 2006.
\newblock \doi{10.1094/PD-90-0650}.

\bibitem[Madden et~al.(2007)Madden, Hughes, and van~den
  Bosch]{madden2007epidemics}
Laurence~V. Madden, Gareth Hughes, and Frank van~den Bosch.
\newblock \emph{The Study of Plant Disease Epidemics}.
\newblock APS Press, 2007.
\newblock ISBN 9780890543542.

\bibitem[Magarey et~al.(2005{\natexlab{a}})Magarey, Seem, Weiss, Gillespie, and
  Huber]{magarey2005wetness}
R.~D. Magarey, R.~C. Seem, A.~Weiss, T.~J. Gillespie, and L.~Huber.
\newblock Estimating surface wetness on plants.
\newblock In J.~L. Hatfield and J.~M. Baker, editors, \emph{Micrometeorology in
  Agricultural Systems}, volume~47 of \emph{Agronomy Monographs}. American
  Society of Agronomy, Crop Science Society of America, and Soil Science
  Society of America, 2005{\natexlab{a}}.
\newblock \doi{10.2134/agronmonogr47.c10}.

\bibitem[Magarey et~al.(2005{\natexlab{b}})Magarey, Sutton, and
  Thayer]{magarey2005}
Robert~D. Magarey, Thomas~B. Sutton, and Charles~L. Thayer.
\newblock A simple generic infection model for foliar fungal plant pathogens.
\newblock \emph{Phytopathology}, 95:\penalty0 92--100, 2005{\natexlab{b}}.
\newblock \doi{10.1094/PHYTO-95-0092}.

\bibitem[Mahadevakumar et~al.(2026)Mahadevakumar, Sarma, Danteswari, Mahesh,
  Sridhar, Patro, and Chandranayaka]{mahadevakumar2026}
Shivannegowda Mahadevakumar, Pullabhotla V. S. R.~N. Sarma, Chalasani
  Danteswari, Madappa Mahesh, Kandikere~R. Sridhar, T.~S. S.~K. Patro, and
  Siddaiah Chandranayaka.
\newblock First report of {Puccinia menthae} associated with leaf rust of sweet
  marjoram ({Origanum majorana} l.) from india.
\newblock \emph{Journal of Applied Research on Medicinal and Aromatic Plants},
  53:\penalty0 100725, 2026.
\newblock \doi{10.1016/j.jarmap.2026.100725}.

\bibitem[McKay et~al.(1979)McKay, Beckman, and Conover]{mckay1979}
M.~D. McKay, R.~J. Beckman, and W.~J. Conover.
\newblock A comparison of three methods for selecting values of input variables
  in the analysis of output from a computer code.
\newblock \emph{Technometrics}, 21:\penalty0 239--245, 1979.
\newblock \doi{10.1080/00401706.1979.10489755}.

\bibitem[Morris(1991)]{morris1991}
Max~D. Morris.
\newblock Factorial sampling plans for preliminary computational experiments.
\newblock \emph{Technometrics}, 33:\penalty0 161--174, 1991.
\newblock \doi{10.1080/00401706.1991.10484804}.

\bibitem[Oreskes et~al.(1994)Oreskes, Shrader-Frechette, and
  Belitz]{oreskes1994}
Naomi Oreskes, Kristin Shrader-Frechette, and Kenneth Belitz.
\newblock Verification, validation, and confirmation of numerical models in the
  earth sciences.
\newblock \emph{Science}, 263:\penalty0 641--646, 1994.
\newblock \doi{10.1126/science.263.5147.641}.

\bibitem[Parnell et~al.(2017)Parnell, van~den Bosch, Gottwald, and
  Gilligan]{parnell2017}
Stephen Parnell, Frank van~den Bosch, Tim Gottwald, and Christopher~A.
  Gilligan.
\newblock Surveillance to inform control of emerging plant diseases: an
  epidemiological perspective.
\newblock \emph{Annual Review of Phytopathology}, 55:\penalty0 591--610, 2017.
\newblock \doi{10.1146/annurev-phyto-080516-035334}.

\bibitem[Pautasso et~al.(2012)Pautasso, D{\"o}ring, Garbelotto, Pellis, and
  Jeger]{pautasso2012}
Marco Pautasso, Thomas~F. D{\"o}ring, Matteo Garbelotto, Lorenzo Pellis, and
  Mike~J. Jeger.
\newblock Impacts of climate change on plant diseases: opinions and trends.
\newblock \emph{European Journal of Plant Pathology}, 133:\penalty0 295--313,
  2012.
\newblock \doi{10.1007/s10658-012-9936-1}.

\bibitem[Peng(2011)]{peng2011}
Roger~D. Peng.
\newblock Reproducible research in computational science.
\newblock \emph{Science}, 334:\penalty0 1226--1227, 2011.
\newblock \doi{10.1126/science.1213847}.

\bibitem[Pianosi et~al.(2016)Pianosi, Beven, Freer, Hall, Rougier, Stephenson,
  and Wagener]{pianosi2016}
Francesca Pianosi, Keith Beven, Jim Freer, Jim~W. Hall, Jonathan Rougier,
  David~B. Stephenson, and Thorsten Wagener.
\newblock Sensitivity analysis of environmental models: A systematic review
  with practical workflow.
\newblock \emph{Environmental Modelling and Software}, 79:\penalty0 214--232,
  2016.
\newblock \doi{10.1016/j.envsoft.2016.02.008}.

\bibitem[S{\'a}ez(2026)]{saez2026oregano_software}
Nicol{\'a}s S{\'a}ez.
\newblock Oregano rust climate-driven agent-based model: Python source and
  monte carlo simulation outputs (v1.0.0), 2026.
\newblock URL \url{https://doi.org/10.5281/zenodo.24142228}.
\newblock Research software and simulation-derived outputs; MIT code and CC BY
  4.0 original results and figures.

\bibitem[Saltelli et~al.(2010)Saltelli, Annoni, Azzini, Campolongo, Ratto, and
  Tarantola]{saltelli2010}
Andrea Saltelli, Paola Annoni, Ivano Azzini, Francesca Campolongo, Marco Ratto,
  and Stefano Tarantola.
\newblock Variance based sensitivity analysis of model output: Design and
  estimator for the total sensitivity index.
\newblock \emph{Computer Physics Communications}, 181:\penalty0 259--270, 2010.
\newblock \doi{10.1016/j.cpc.2009.09.018}.

\bibitem[Saltelli et~al.(2019)Saltelli, Aleksankina, Becker, Fennell, Ferretti,
  Holst, Li, and Wu]{saltelli2019}
Andrea Saltelli, Ksenia Aleksankina, William Becker, Pamela Fennell, Federico
  Ferretti, Niels Holst, Sushan Li, and Qiongli Wu.
\newblock Why so many published sensitivity analyses are false: A systematic
  review of sensitivity analysis practices.
\newblock \emph{Environmental Modelling and Software}, 114:\penalty0 29--39,
  2019.
\newblock \doi{10.1016/j.envsoft.2019.01.012}.

\bibitem[Sandve et~al.(2013)Sandve, Nekrutenko, Taylor, and Hovig]{sandve2013}
Geir~Kjetil Sandve, Anton Nekrutenko, James Taylor, and Eivind Hovig.
\newblock Ten simple rules for reproducible computational research.
\newblock \emph{PLoS Computational Biology}, 9:\penalty0 e1003285, 2013.
\newblock \doi{10.1371/journal.pcbi.1003285}.

\bibitem[Sentelhas et~al.(2007)Sentelhas, Gillespie, and Santos]{sentelhas2007}
Paulo~C. Sentelhas, Terry~J. Gillespie, and Eduardo~A. Santos.
\newblock Leaf wetness duration measurement: comparison of cylindrical and flat
  plate sensors under different field conditions.
\newblock \emph{International Journal of Biometeorology}, 51:\penalty0
  265--273, 2007.
\newblock \doi{10.1007/s00484-006-0070-7}.

\bibitem[Shaw and Pautasso(2014)]{shaw2014}
M.~W. Shaw and M.~Pautasso.
\newblock Networks and plant disease management: concepts and applications.
\newblock \emph{Annual Review of Phytopathology}, 52:\penalty0 477--493, 2014.
\newblock \doi{10.1146/annurev-phyto-102313-050229}.

\bibitem[Sobol(2001)]{sobol2001}
I.~M. Sobol.
\newblock Global sensitivity indices for nonlinear mathematical models and
  their monte carlo estimates.
\newblock \emph{Mathematics and Computers in Simulation}, 55:\penalty0
  271--280, 2001.
\newblock \doi{10.1016/S0378-4754(00)00270-6}.

\bibitem[Solano-B{\'a}ez et~al.(2026)Solano-B{\'a}ez, Beltr{\'a}n-Pe{\~n}a,
  Victoria-Arellano, Tovar-Pedraza, Flores-Moctezuma, and
  M{\'a}rquez-Licona]{solanobaez2026}
Alma~Rosa Solano-B{\'a}ez, Hugo Beltr{\'a}n-Pe{\~n}a, Alfonso~Daniel
  Victoria-Arellano, Juan~Manuel Tovar-Pedraza, Hilda~Elizabet
  Flores-Moctezuma, and Guillermo M{\'a}rquez-Licona.
\newblock First report of {Puccinia menthae} causing leaf rust on oregano
  ({Origanum vulgare}) in {Mexico}.
\newblock \emph{Plant Disease}, 110:\penalty0 538, 2026.
\newblock \doi{10.1094/PDIS-07-25-1423-PDN}.

\bibitem[Sparks et~al.(2014)Sparks, Forbes, Hijmans, and Garrett]{sparks2014}
A.~H. Sparks, G.~A. Forbes, R.~J. Hijmans, and K.~A. Garrett.
\newblock Climate change may have limited effect on global risk of potato late
  blight.
\newblock \emph{Global Change Biology}, 20:\penalty0 3621--3631, 2014.
\newblock \doi{10.1111/gcb.12587}.

\bibitem[Spearman(1904)]{spearman1904}
Charles Spearman.
\newblock The proof and measurement of association between two things.
\newblock \emph{The American Journal of Psychology}, 15:\penalty0 72--101,
  1904.
\newblock \doi{10.2307/1412159}.

\bibitem[Tisue and Wilensky(2004)]{tisue2004}
Seth Tisue and Uri Wilensky.
\newblock Netlogo: A simple environment for modeling complexity.
\newblock \url{https://ccl.northwestern.edu/papers/netlogo-iccs2004.pdf}, 2004.
\newblock International Conference on Complex Systems, Boston.

\bibitem[Turechek and McRoberts(2013)]{turechek2013scale}
William~W. Turechek and Neil McRoberts.
\newblock Considerations of scale in the analysis of spatial pattern of plant
  disease epidemics.
\newblock \emph{Annual Review of Phytopathology}, 51:\penalty0 453--472, 2013.
\newblock \doi{10.1146/annurev-phyto-081211-173017}.

\bibitem[van~den Bosch et~al.(1999)van~den Bosch, Metz, and
  Zadoks]{vandenbosch1999}
F.~van~den Bosch, J.~A.~J. Metz, and J.~C. Zadoks.
\newblock Pandemics of focal plant disease, a model.
\newblock \emph{Phytopathology}, 89:\penalty0 495--505, 1999.
\newblock \doi{10.1094/PHYTO.1999.89.6.495}.

\bibitem[Van~der Plank(1963)]{vanderplank1963}
J.~E. Van~der Plank.
\newblock \emph{Plant Diseases: Epidemics and Control}.
\newblock Academic Press, 1963.

\bibitem[Van~der Plank(1965)]{vanderplank1965}
J.~E. Van~der Plank.
\newblock Dynamics of epidemics of plant disease: Population bursts of fungi,
  bacteria, or viruses in field and forest make an interesting dynamical study.
\newblock \emph{Science}, 147:\penalty0 120--124, 1965.
\newblock \doi{10.1126/science.147.3654.120}.

\bibitem[Virtanen et~al.(2020)Virtanen, Gommers, Oliphant,
  et~al.]{virtanen2020}
Pauli Virtanen, Ralf Gommers, Travis~E. Oliphant, et~al.
\newblock Scipy 1.0: Fundamental algorithms for scientific computing in
  {Python}.
\newblock \emph{Nature Methods}, 17:\penalty0 261--272, 2020.
\newblock \doi{10.1038/s41592-019-0686-2}.

\bibitem[Wilensky(1999)]{wilensky1999}
Uri Wilensky.
\newblock {NetLogo}.
\newblock \url{https://ccl.northwestern.edu/netlogo/}, 1999.
\newblock Center for Connected Learning and Computer-Based Modeling,
  Northwestern University.

\bibitem[Wilson et~al.(2014)Wilson, Aruliah, Brown, et~al.]{wilson2014}
Greg Wilson, D.~A. Aruliah, C.~Titus Brown, et~al.
\newblock Best practices for scientific computing.
\newblock \emph{PLoS Biology}, 12:\penalty0 e1001745, 2014.
\newblock \doi{10.1371/journal.pbio.1001745}.

\bibitem[Wilson et~al.(2017)Wilson, Bryan, Cranston, Kitzes, Nederbragt, and
  Teal]{wilson2017}
Greg Wilson, Jennifer Bryan, Karen Cranston, Justin Kitzes, Lex Nederbragt, and
  Tracy~K. Teal.
\newblock Good enough practices in scientific computing.
\newblock \emph{PLoS Computational Biology}, 13:\penalty0 e1005510, 2017.
\newblock \doi{10.1371/journal.pcbi.1005510}.

\bibitem[Zhang and DeAngelis(2020)]{zhang2020abm}
Bo~Zhang and Donald~L. DeAngelis.
\newblock An overview of agent-based models in plant biology and ecology.
\newblock \emph{Annals of Botany}, 126:\penalty0 539--557, 2020.
\newblock \doi{10.1093/aob/mcaa043}.

\end{thebibliography}

\end{document}